\documentclass[a4paper,fleqn]{cas-sc}
\usepackage[authoryear]{natbib}
\def\tsc#1{\csdef{#1}{\textsc{\lowercase{#1}}\xspace}}
\tsc{WGM}
\tsc{QE}
\begin{document}
\let\WriteBookmarks\relax
\def\floatpagepagefraction{1}
\def\textpagefraction{.001}

\shorttitle{Resonances of nonminimally coupled matter fields in scalar thick branes}

\shortauthors{M.T. Rohman}  

\title [mode = title]{Resonances of nonminimally coupled matter fields in scalar thick branes}  




\author[1]{Muhammad Taufiqur Rohman}[orcid=0000-0002-6876-4133]

\cormark[1]


\ead{m.taufiqur25@gmail.com}


\credit{}

\affiliation[1]{organization={Independent Researcher},
            city={Jepara},
%          citysep={}, % Uncomment if no comma needed between city and postcode
            postcode={59464}, 
            country={Indonesia}}

%\author[2]{}%[]

% Footnote of the second author

% Email id of the second author
%\ead{}



%\affiliation[2]{organization={},
 %           addressline={}, 
  %          city={},
%          citysep={}, % Uncomment if no comma needed between city and postcode
   %         postcode={}, 
  %          state={},
   %         country={}}

\cortext[1]{Corresponding author}



\begin{abstract}
We investigated resonances of several types of matter fields Kaluza-Klein (KK) modes, namely scalar, vector, and spinor fields, each of which is nonminimally coupled to gravity through the Ricci scalar $R$ in scalar thick branes background. We consider two types of scalar thick brane especially for spinor field, because of different effective potential profiles. 
In the case of the scalar and vector matter fields, the effective potentials in the corresponding Schr\"odinger-like equations exhibit $\mathbb{Z}_2$ symmetry along the extra dimension and have a volcano-like profile. We numerically solved the equations governing the scalar and vector KK modes by imposing initial conditions at the origin for different values of the coupling constants. Then, we calculated the corresponding relative probability as a function of mass squared, $P(m^2)$. The peaks with higher probability correspond to resonant or quasi-bound states. Furthermore, the lifetime $\tau$ of each resonant state on the brane is determined by analyzing the full width at half maximum of the corresponding resonance peak. We also investigated the dependence of the resonant states on the coupling constants by plotting $\xi$ vs $P_{\text{max}}$ and $\xi$ vs $m^2$ for the scalar field, as well as $\lambda$ vs $P_{\text{max}}$ and $\lambda$ vs $m^2$ for the vector field. 
In the case of the spinor field, the effective potential is asymmetric with respect to the extra dimensional coordinate and does not exhibit a volcano-like profile in model 1. Meanwhile in model 2, the asymmetric potential exhibits a volcano-like profile. We employed the transfer matrix method to investigate the resonance conditions of the spinor field on the brane. In Model 1, there is no resonance, as the potential takes the form of an asymmetric well. In contrast, model 2 exhibits resonances, which are also influenced by the coupling constant $\eta$. A larger $\eta$ results in a greater number of resonances at higher energy ranges.
\end{abstract}

%	\item We comprehensively investigate the resonances of matter fields nonminimally coupled to gravity in two scalar thick brane configurations, as well as their lifetimes.
	
%	\item For the symmetric structures associated with scalar and vector matter fields, the relative probability method is employed to identify quasi-bound states and determine their lifetimes, $\tau$, on the brane. The coupling constants play an important role, as higher coupling values correspond to longer lifetimes.
	
%	\item Resonances of spinor KK modes are found on a noncompact scalar brane. The matrix transfer method is used because the effective potentials of spinor fields are asymmetric. Higher values of the nonminimal coupling constant $\eta$ lead to a greater number of resonances at higher energy ranges.

%Keywords

\maketitle

\section{Introduction}
In modern theoretical physics, the concept of extra dimensions has emerged as one of the central ideas following the development of string theory and M-theory. These frameworks have given rise to the braneworld scenario, in which the observable four-dimensional universe is viewed as a hypersurface, known as a brane, embedded in a higher-dimensional space referred to as the \textit{bulk} \citep{Akama1982,Rubakov1983}. Within this framework, Standard Model particles and non-gravitational interactions are confined to the brane, whereas gravitons are allowed to propagate throughout the bulk \citep{Arkani-Hamed1998}. This scenario provided a new perspective on fundamental problems in physics, including the hierarchy problem between the electroweak (TeV) and Planck scales, as well as the possibility of unifying the fundamental interactions. Among the most widely studied braneworld scenarios is the Randall-Sundrum (RS) model \citep{Randall1999a,Randall1999b}, which demonstrates that the extra dimension need not be compactified to a small length scale as in the Kaluza-Klein (KK) framework, 	provided that the spacetime possesses a warped extra dimension. In the RS II model, the graviton zero mode can be localized on the brane due to the presence of an exponential warp factor in the five-dimensional anti-de Sitter ($\text{AdS}_5$) bulk, thereby recovering four-dimensional gravitational behavior at low energy scales \citep{Randall1999b}.

One of the major directions in the development of braneworld studies concerns the mechanism of field localization. Localization is a crucial aspect because the viability of a braneworld model is determined not only by its ability to recover four-dimensional gravity, but also by its capacity to explain why the fields constituting the Standard Model can remain confined to the brane, i.e. the observable universe. Various studies have shown that scalar fields can generally be localized naturally, whereas vector and spinor fields often require additional mechanisms, such as Yukawa couplings to background scalar fields responsible for generating the brane structure \citep{Liang2009,Alencar2014,Wulandari2019}. In most cases, the localized states correspond to the zero mode, while massive KK modes do not generally exhibit satisfactory localization properties. As a consequence, a number of studies have explored quasi-localization or resonant phenomena for various types of fields within the braneworld framework. A resonance, or quasi-bound state, corresponds to a situation in which a massive field remains temporarily confined on the brane before escaping into the extra dimensional bulk through quantum tunneling across the associated effective potential \citep{Almeida2009,Liu2009}. 

In the study of massive KK resonances on brane, the choice of numerical methodology is highly dictated by the geometric symmetry of the effective potential. Generally, the relative probability method has been widely employed. It identifies resonances by defining a relative probability variable and searching for large probability amplitudes of massive modes confined within a narrow spatial region near the brane \citep{Almeida2009,Liu2009}. However, this method strictly relies on specific initial conditions at the brane origin, making it unsuitable for asymmetric brane configurations. To overcome this limitation, the transfer matrix method, extensively utilized for RS models, offers a universal alternative \citep{Landim2011,Landim2012}. By mapping the extra dimensional equation of motion to a one-dimensional Schr\"odinger-like quantum scattering problem, this approach calculates the transmission coefficient across an arbitrary potential profile. Consequently, the transfer matrix method operates independently of spatial parity, allowing it to efficiently and consistently probe resonances in both symmetric and asymmetric brane scenarios.
One study has been done on Kalb-Ramond field resonance on symmetric and asymmetric thick branes using the transfer matrix method \citep{Du2013}. 

For fields that exhibit resonances at multiple energy levels, the temporal evolution of these resonant states can be analyzed to determine their decay rates and bulk-leakage lifetimes directly \citep{Tan2023,Zhu2024}. Physically, long-lived quasi-localized KK modes, characterized by suppressed decay rates and weak couplings to Standard Model fields on the brane, can behave analogously to cold dark matter candidates or dark-sector relics, whereas shorter-lived metastable modes can lose energy into the extra dimensions \citep{Servant2003,Seahra2005}. In particular, sufficiently long-lived scalar or other KK resonances could help account for aspects of the cosmic matter budget without requiring drastic modifications to Standard Model symmetries, offering a phenomenological bridge between extra dimensional dynamics and cosmological observations \citep{Servant2003}.

To enrich the dynamics of spacetime and provide an alternative route to localization problems that are difficult to resolve in the minimal coupling regime, a nonminimal bulk-scalar coupling is introduced. Braneworld models with a nonminimal coupling between gravity in the bulk and the scalar field $\phi(y)$ responsible for generating the brane have been developed, including investigations of the localization properties of free matter fields on the brane \citep{Farakos2007,Guo2012}. On the other hand, localization studies have also explored a different mechanism in which matter fields are nonminimally coupled to gravity within scalar thick brane frameworks with minimal gravitational coupling \citep{Moazzen2017,Zhao2023}. In a recent study of localization of matter fields, including scalar, vector, and spinor fields, nonminimally coupled to the Ricci scalar, it was demonstrated that only the zero mode can be shown to confine on the brane and satisfy the localization condition, whereas the massive KK modes remain not localized \citep{Rohman2024}. Nevertheless, the behavior of these KK modes has not yet been investigated in detail, particularly with regard to the possibility of forming quasi-bound states. Therefore, investigating the spectral profiles and lifetimes of resonances associated with KK modes in the presence of nonminimal coupling is an important step toward assessing the physical viability of such models.

This article is organized as follows. In Section 2, we briefly review the thick brane configuration generated by the scalar field $\phi(y)$, which serves as the background for the localization and resonance analysis of matter fields. In Section 3, we consider the dimensional reduction of a five-dimensional scalar matter field $\Phi(x^M)$, nonminimally coupled to gravity, into an effective four-dimensional scalar field, subject to the localization condition. The KK modes with $m^2>0$ do not satisfy this condition and therefore require an analysis based on the relative probability of finding the corresponding KK modes on the brane. Using the thick brane background introduced in Section 2, we numerically evaluate the relative probability function $P(m^2)$ over a prescribed energy range and identify the resulting probability peaks as resonant states. Then, we investigate how the coupling constant $\xi$ affects these peaks, as well as their corresponding energies $m^2$. In Section 4, in the same way as in the case of scalar field, we also study resonances for vector-gravity coupling. In Section 5, we examine the occurrence of resonances in spinor field nonminimally coupled to gravity. Since the effective potential for the spinor-gravity field equation is asymmetric, we use the transfer matrix method to analyze the resonance.

\section{Scalar-generated thick branes}
We consider a five-dimensional braneworld generated by a background scalar field $\phi(y)$. The corresponding action is given by
\begin{equation}
	S = \int d^5 x \sqrt{-g} \left[\frac{R}{2} - \frac{1}{2} g^{MN} \partial_M \phi \partial_N \phi - V(\phi) \right] ,
\end{equation}
where $R$ is the Ricci scalar and $V(\phi)$ represents the scalar field potential. The braneworld geometry is described by the following five-dimensional line element
\begin{equation}\label{metrik}
	ds^2 = e^{2A(y)} \eta_{\mu\nu} dx^\mu dx^\nu + dy^2 ,
\end{equation}
where $e^{2A(y)}$ is the warp factor that dynamically couples the extra dimension to the four-dimensional observable universe. This provides a mechanism to address the hierarchy problem without requiring extensions to the Standard Model of particle physics. 
Varying the action with respect to the metric tensor and the scalar field yields the following  background field equations
\begin{align}
	6A'^2 + 3A'' & = -\frac{1}{2} \phi'^2 - V , \\
	6A'^2 & = \frac{1}{2} \phi'^2 - V , \\
	\phi'' + 4A' \phi' & = V_\phi ,
\end{align}
where the primes denote derivatives with respect to the extra dimensional coordinate $y$, and $V_\phi \equiv \partial V / \partial \phi$. To fully determine the background dynamics, three fundamental functions must be specified: $A(y)$, $\phi(y)$, and $V(\phi)$.
Employing the first-order formalism \citep{Csaki2000}, the potential $V(\phi)$ can be expressed in terms of a superpotential $W(\phi)$ as
\begin{equation}
	V (\phi) = \frac{1}{8} \left( \frac{dW}{d \phi} \right)^2 - \frac{2}{3} W^2 .
\end{equation}

\paragraph{Model 1}
By considering a superpotential of the form $W(\phi) = 3 a \sinh (b \phi)$, where $a$ and $b$ are constant parameters, the field equations yield the following exact analytical solutions for the warp factor and the scalar field profile \citep{Liang2009,Bazeia2009}
\begin{equation}
	A(y) = -\frac{1}{3b^2} \ln \left[\sec^2 \left(\frac{3}{2} a b^2 y \right)\right] , \quad
	\phi(y) = \sqrt{3} \ln \left[\sec \left(\frac{ay}{2}\right) + \tan \left(\frac{ay}{2}\right)\right] .
\end{equation}
Introducing the conformal coordinate transformation $dz = e^{-A} dy$ and fixing the parameter $b^2 = 1/3$, the warp function and scalar field profiles can be recast in terms of the extra dimensional conformal coordinate $z$ as
\begin{align}
	A(z) & = - \ln \left(1 + \frac{a^2 z^2}{4}\right) , \label{warp-z} \\
	\phi(z) & = \sqrt{3} \ln \left(\sqrt{1 + \frac{a^2 z^2}{4}} + \frac{a^2 z^2}{2} \right) .
\end{align}

\paragraph{Model 2}
The superpotential considered is $ W(\phi) =  3a \sin (b \phi) $ where $a$ and $b$ are constant parameters. From the field equations, the warp function and scalar profile are \citep{Liang2009,Bazeia2009}
\begin{equation}
	A(y) = -\frac{2}{3b^2} \ln \left(q \cosh \left(\frac{3}{2}ab^2 y\right)\right), \quad 
	\phi(y) = \pm \frac{1}{b}\arcsin\!\left(\tanh\!\left(\frac{3}{2}ab^2 y\right)\right),
\end{equation}
and by the extra coordinate transformation, setting $b^2 = 2/3$, they are equivalent to 
\begin{align}
	A(z) & = - \ln \left( q \sqrt{1 + \frac{a^2 z^2}{q^2}} \right) , \label{warp-2} \\
	\phi (z) & = \sqrt{\frac{3}{2}} \arcsin \left[\tanh \left({\rm arcsinh} \left(\frac{az}{q} \right) \right)\right], \label{bulk-2}
\end{align}
where $q>0$ is a integration constant.

For the first profile, the field passes smoothly through $\phi(0) = 0$ at the brane core but diverges to $\pm\infty$ at the finite boundaries $y = \pm\pi/a$. Physically, this finite-distance divergence signals either a naked singularity or the vanishing of the warp factor, meaning the extra dimension is dynamically bounded within $(-\pi/a, \pi/a)$ with parameter $a$ controlling its effective size. 
For the second profile, it yields smooth kink and anti-kink domain wall solutions that approach finite asymptotic vacuum values $\pm\pi/(2b)$ as $y \to \pm\infty$. Because the field remains nonsingular across the entire real line, the extra dimension is infinite (noncompact), with $ab^2$ governing the brane thickness and $b$ setting the asymptotic vacuum amplitude.

In the next sections, we investigate the resonance spectra of scalar, vector, and spinor matter fields, each nonminimally coupled to gravity within the geometrical framework of these models of minimally coupled scalar thick brane.
For the scalar and vector fields, Models 1 and 2 exhibit similar characteristics, i.e. symmetric volcano-shaped effective potentials. Therefore, we choose our analysis only to Model 1. In contrast, for the spinor field, the two models exhibit distinct effective potential profiles in the corresponding Schr\"odinger-like equation. Model 1 produces an asymmetric potential well, for which the asymptotic potential approaches nonzero constants as $z\rightarrow\pm\infty$.  Model 2 exhibits an asymmetric volcano-like potential profile, with $U(z\rightarrow\pm\infty)\rightarrow 0$ \citep{Rohman2024}. Since Model 1 is not expected to support spinor resonances (which we will prove later in Subsection \ref{ss-spinor-1}), we focus our investigation on Model 2.

	\section{Scalar coupled nonminimally to gravity}
\subsection{Field equations}
Consider a five-dimensional scalar field $\Phi (x^M)$ coupled nonminimally to gravity. The action is given as follows
\begin{equation}\label{aksi-skalar}
	S = \int d^5x \sqrt{-g} \left(\frac{1}{2} g^{MN} \partial_M \Phi \partial_N \Phi + \xi R \Phi^2 \right) ,
\end{equation}
where $R$ is Ricci scalar and $\xi$ is a coupling constant. 
In this case, we assume that the backreaction is neglected, the field $\Phi$ does not contributed to background gravity. By varying the action (\ref{aksi-skalar}) with respect to $\Phi$, the field equation is obtained,
\begin{equation}\label{12}
	\partial_M \left(\sqrt{-g} g^{MN} \partial_N \Phi \right) - \sqrt{-g} \xi R \Phi = 0 .
\end{equation}
By considering a spacetime with conformally flat metric and extra coordinate $z$,  
\begin{equation}\label{metrik-z}
	ds^2 = e^{2A (z)} \left( -dt^2 + \eta_{ij} dx^i dx^j + dz^2  \right), 
\end{equation}
then the field equation (\ref{12}) becomes
\begin{equation}\label{14}
	- \partial_t^2 \Phi + \partial_i \partial^i \Phi + \partial_z^2 \Phi + 3 \partial_z A \partial_z \Phi - \xi e^{2A} R \Phi = 0 .
\end{equation}
By decomposing the five-dimensional field $\Phi (x^\mu, z) = \psi (t,z) \varphi (x^i) e^{-\frac{3}{2} A(z)}$, then the equation (\ref{14}) can be rewritten as
\begin{equation}
	- \ddot{\psi} + \psi'' - U \psi - k^2 \psi = 0 ,
\end{equation}
the dot is derivative with respect to $t$, the prime is derivative to $z$, and $k$ is a constant that satisfies $ \partial_i^2 \varphi + k^2 \varphi = 0$. The effective potential is
\begin{equation}
	U = \frac{9}{4} A'^2 + \frac{3}{2} A'' + e^{2A} \xi R . 
\end{equation}
The metric (\ref{metrik-z}) leads to the following Ricci scalar
\begin{equation}\label{Ricci-z}
	R = -e^{-2A} \left(8 A'' + 12 A'^2 \right). 
\end{equation}
Thus, the effective potential explicitly depends on $A'$ and $A''$, 
\begin{equation}\label{Potensial-skalar}
	U = \left( \frac{9}{4} - 12 \xi \right) A'^2 + \left(\frac{3}{2} - 8\xi \right) A'' . 
\end{equation}
The field equation above is not yet purely a function of the extra coordinate. To obtain a one-dimensional Schr\"odinger-like equation, the function $\psi$ is decomposed into oscillation modes, $\psi(t,z) = \chi (z) e^{i\omega t}$, yielding
\begin{equation}\label{Schrodinger}
	- \chi'' + U \chi = (\omega^2 - k^2) \chi = m^2 \chi ,
\end{equation}
where $\omega^2 - k^2$ is the mass of KK mode. 

\paragraph{Localization conditions}
For the brane configuration described by the warp factor in equation (\ref{warp-z}), the effective potential in the Schr\"odinger-like equation allows the scalar field to be localized on the brane for coupling constants $\xi \neq \frac{3}{16}$. Through the field decomposition, the five-dimensional action in equation (\ref{aksi-skalar}) can be reduced to an effective four-dimensional action. The localization conditions satisfied by the scalar zero mode are given by
\begin{align}
	N & = \int_{-\infty}^{\infty} \chi^2(z) dz = 1 , \\
	m_0^2 & = \int_{-\infty}^{\infty} \left(\chi'^2 - 3A' \chi' \chi + \left(\frac{9}{4} A'^2 - 16\xi A'' - 24 \xi A'^2 \right) \chi^2 \right) dz < \infty .
\end{align}
Thus, the scalar zero mode can be localized on the brane, as discussed in detail in Ref \citep{Rohman2024}. In contrast, the scalar KK modes do not satisfy these localization conditions and are therefore nonlocalized. The possible quasi-localization or resonant behavior of these scalar KK modes on the brane has not yet been investigated, particularly whether the modes can remain temporarily confined to the brane before eventually escaping into the extra dimension.

\subsection{Resonances of scalar-gravity}
For the case of KK modes with $m^2>0$, the wave function $\chi(z)$ generally no longer decays to zero as $z\rightarrow\pm\infty$. Instead, $\chi(z)$ oscillates along the extra dimensional coordinate, with an amplitude that can be relatively large in the vicinity of the brane. The probability of finding a KK mode with a given energy $m^2$ on the brane is defined as \citep{Almeida2009,Liu2009}
\begin{equation}\label{probability}
	P(m^2) = \frac{\int_{-z_b}^{z_b} |\chi(z)|^2 dz}{\int_{-z_\text{max}}^{z_\text{max}} |\chi (z)|^2 dz} .
\end{equation}
This quantity is referred to as the relative probability. We determine the integration limits, $\pm z_b$, by the distance between the two maxima of the effective potential, which defines the region where the matter field is most likely to be found. The maximum limit of integration is chosen to be $z_\text{max}=10z_b$. The wave function $\chi(z)$ is obtained as a solution to the Schrödinger-like equation (\ref{Schrodinger}).

\begin{figure}
	\centering
	\includegraphics[width=0.4\linewidth]{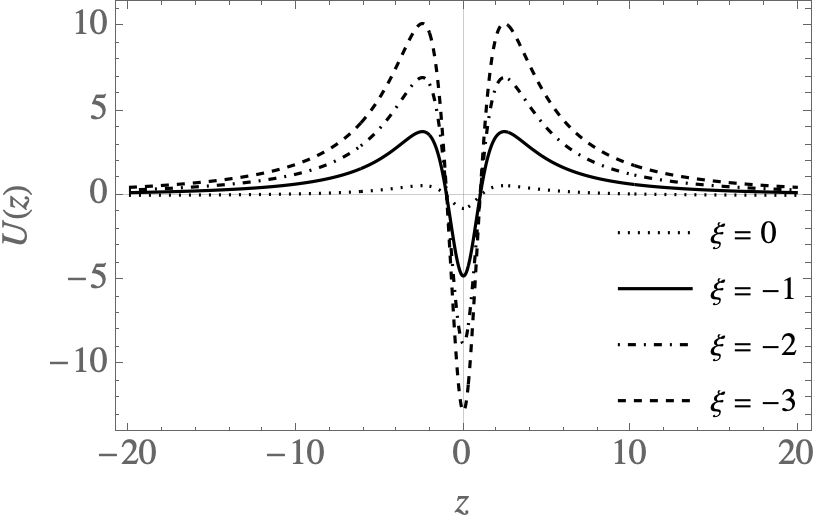} \hspace{0.2cm}
	\includegraphics[width=0.4\linewidth]{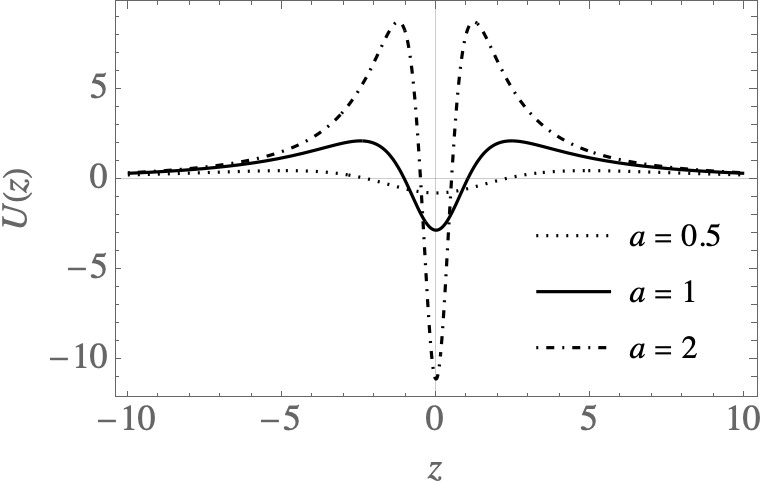} 
	\caption{The effective potential $U(z)$ for some values of $\xi$ (with $a = 1$), and some values of $a$ (with $\xi = -1$).}
	\label{fig:potensial2}
\end{figure}

Considering the thick brane configuration described by the warp factor in equation (\ref{warp-z}), the effective potential takes the form
\begin{equation}\label{Uz}
	U(z) = - \frac{4a^2 (16\xi -3) (a^2 z^2 - 1)}{(a^2 z^2 + 4)^2} .
\end{equation}
The effective potential $U(z)$ exhibits a volcano-like profile, as illustrated in Figure \ref{fig:potensial2} for different values of the coupling constant $\xi$ and parameter $a$.
In the asymptotic region, the effective potential vanishes as $z\rightarrow\pm\infty$. The potential also vanishes for $a=0$, $\xi=\frac{3}{16}$, or at $z=\pm\frac{1}{a}$ for $a\neq 0$, and consequently cannot provide confinement. For $\xi>\frac{3}{16}$, the minimum of the potential does not occur at $z=0$, and the potential does not possess confining barriers that can support quasi-localized states. However, for $\xi<\frac{3}{16}$, the potential forms a well bounded by potential barriers, with the well depth and barrier height determined by $\xi$. As $\xi$ becomes more negative, the potential well becomes deeper and the barriers become higher. Therefore, this effective potential profile, given by equation (\ref{Uz}), allows the field to exhibit localized or quasi-localized behavior. The maximum value of $U(z)$, corresponding to the barrier peaks for $\xi<\frac{3}{16}$, is
\begin{equation}
	U_\text{max} = \frac{a^2}{5} (3-16 \xi), \quad \text{at } z = \pm \frac{\sqrt{6}}{a}. 
\end{equation}
The parameter $a$ determines the distance between the potential barriers and, consequently, characterizes the brane thickness. The positions of the barrier peaks along the $z$-coordinate are subsequently identified as the integration limits $z_b$.

\begin{figure}
	\centering
	\includegraphics[width=0.32\linewidth]{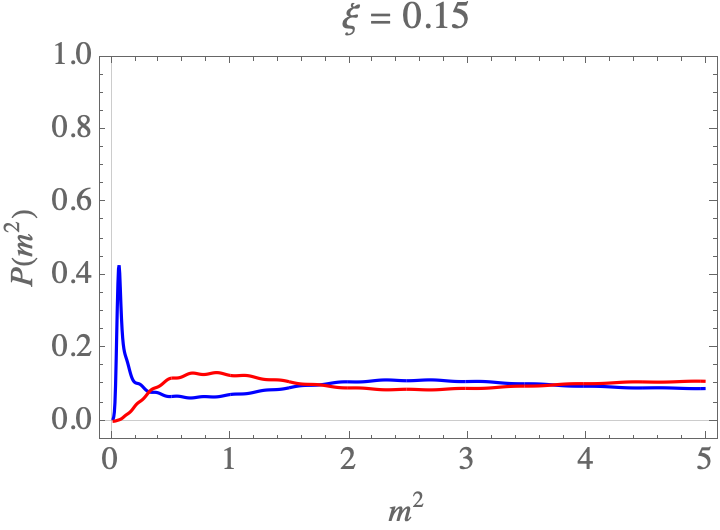}
	\includegraphics[width=0.32\linewidth]{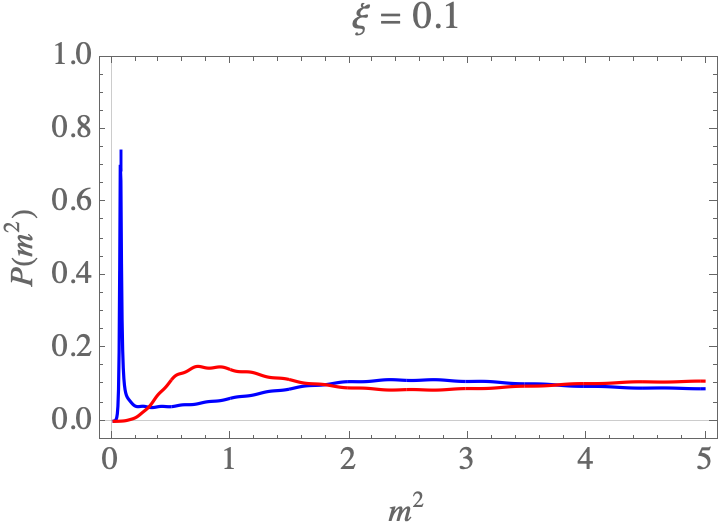}
	\includegraphics[width=0.32\linewidth]{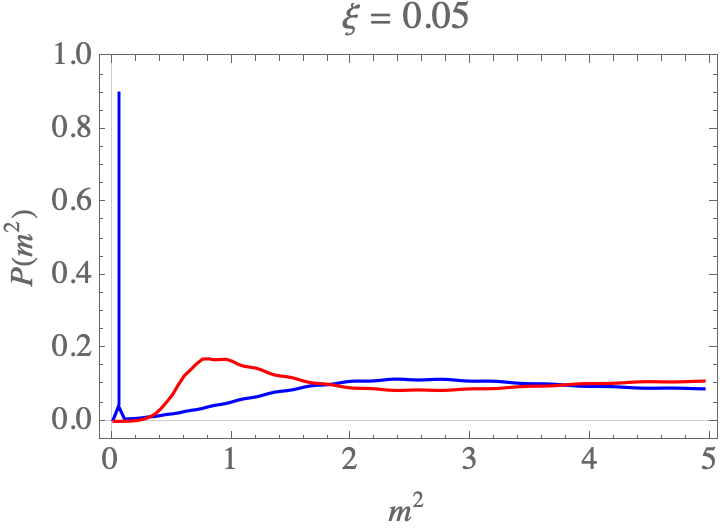} \\ \vspace{0.2cm}
	\includegraphics[width=0.32\linewidth]{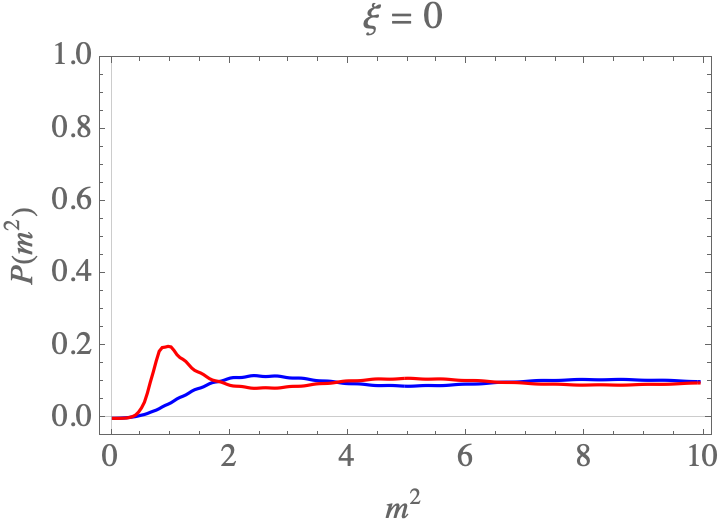}
	\includegraphics[width=0.32\linewidth]{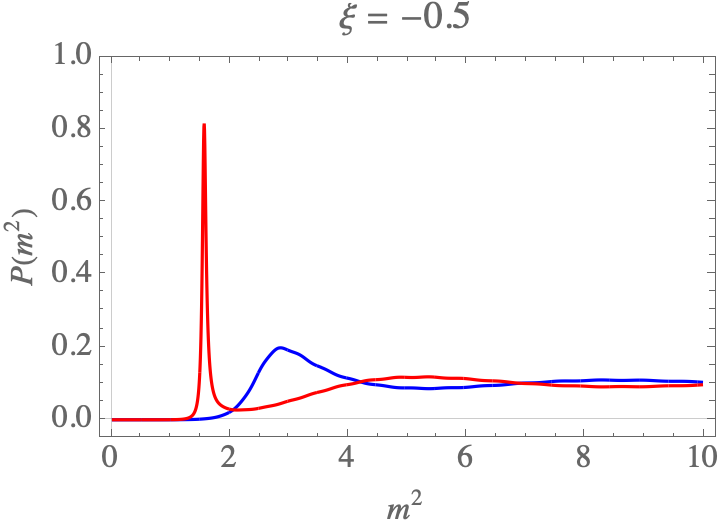} 
	\includegraphics[width=0.32\linewidth]{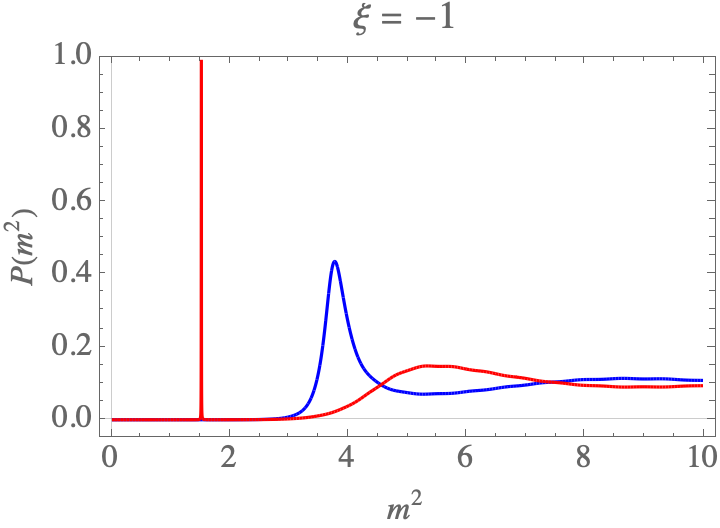} \\ \vspace{0.2cm}
	\includegraphics[width=0.32\linewidth]{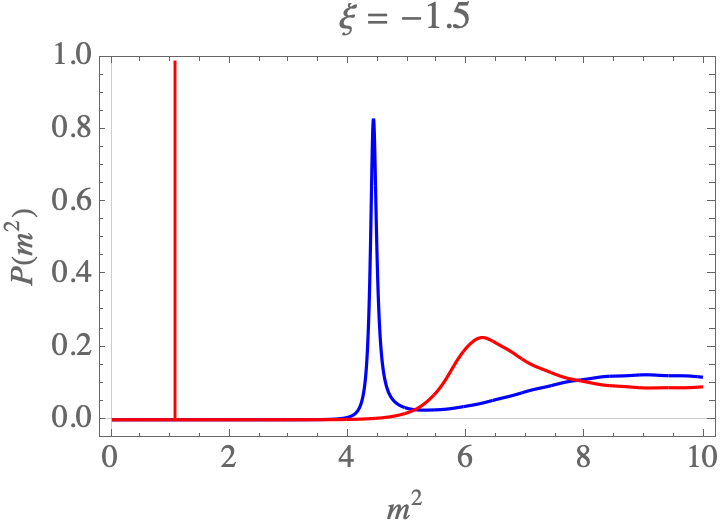} 
	\includegraphics[width=0.32\linewidth]{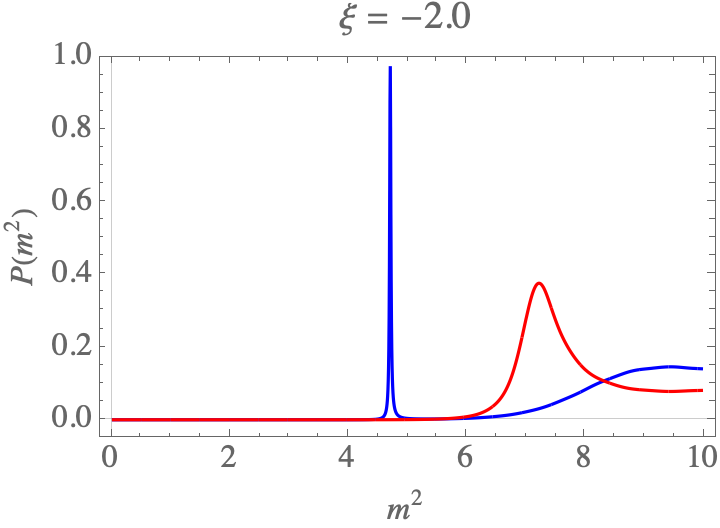} 
	\includegraphics[width=0.32\linewidth]{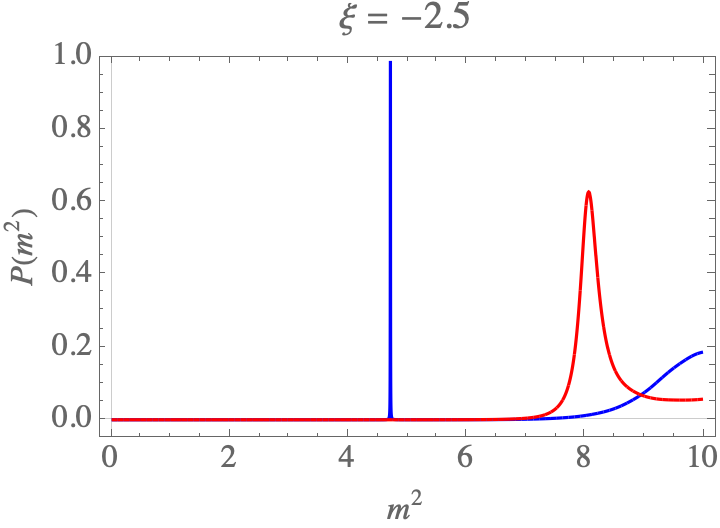} \\ \vspace{0.2cm}
	\includegraphics[width=0.32\linewidth]{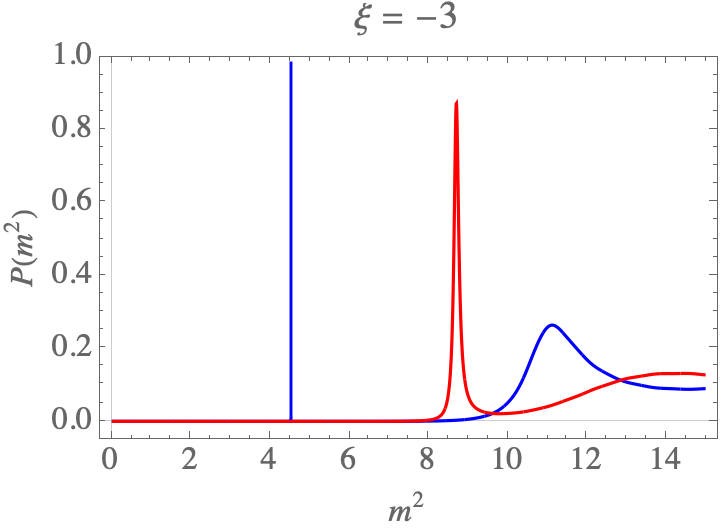} 
	\includegraphics[width=0.32\linewidth]{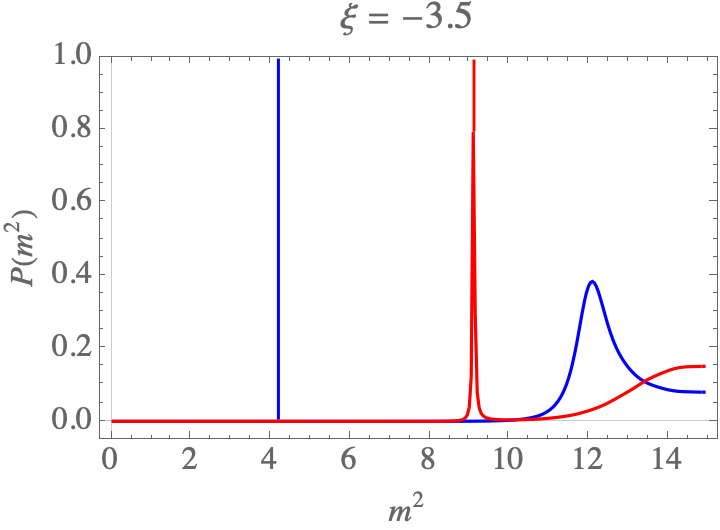}
	\includegraphics[width=0.32\linewidth]{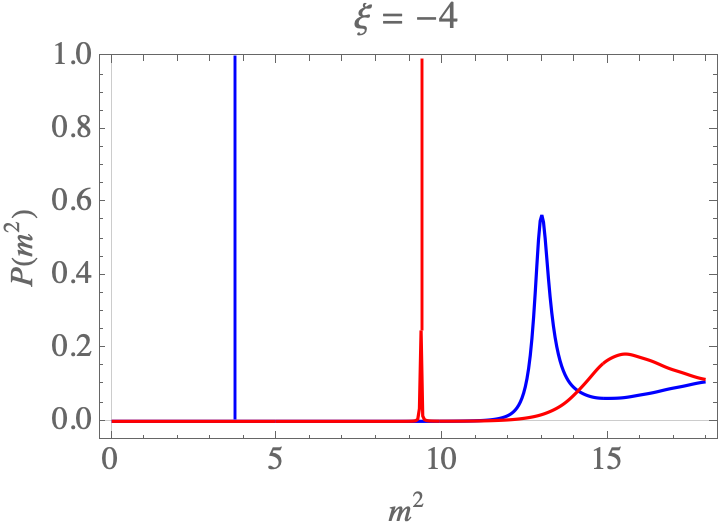}
	\caption{The relative probability $P(m^2)$, with $a = 1$ and several values of $\xi$. The blue curves represent even parity, and the red curves represent odd parity.}
	\label{fig:potensial-probability}
\end{figure}

We now determine the relative probability (\ref{probability}) of finding scalar KK modes on the brane by solving for the field profile $\chi(z)$. Since the effective potential (\ref{Uz}) is symmetric, the field equation for $\chi(z)$ in equation (\ref{Schrodinger}) can be solved numerically by imposing the following boundary conditions:
\begin{align*}
	& \text{even parity: } \chi'(0) = 0, \quad \chi(0)=1,  \\
	& \text{odd parity: }\ \chi'(0) = 1, \quad \chi(0)=0, 
\end{align*}
for each values of $m^2$.
Subsequently, the corresponding solution is used to calculate the probability $P(m^2)$. The value of $P\approx 1$ indicates a high probability of finding the field at the brane position ($z=0$). Thus, each value of $m^2$ yields a corresponding probability $P(m^2)$. Combining these results produces a set of data points that form the plot of $P(m^2)$ vs $m^2$. For a given range of $m^2$, the resulting probability distributions are presented in Figure \ref{fig:potensial-probability}, with the parameter fixed at $a=1$ and several values of the nonminimal coupling constant considered.

\begin{figure}
	\centering
	\includegraphics[width=0.32\linewidth]{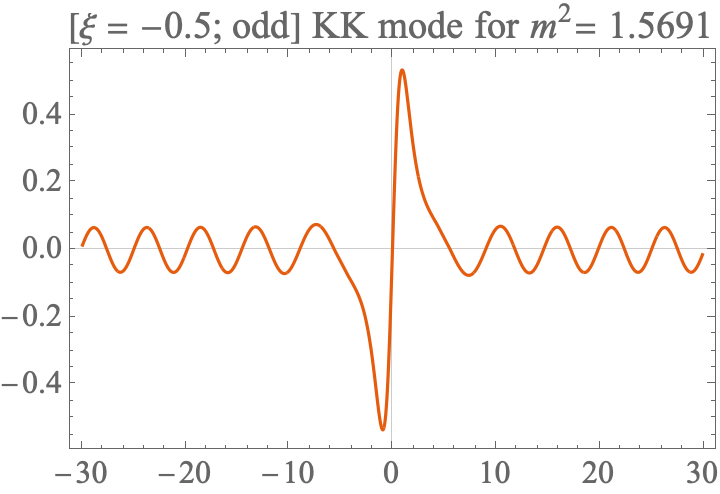} 
	\includegraphics[width=0.32\linewidth]{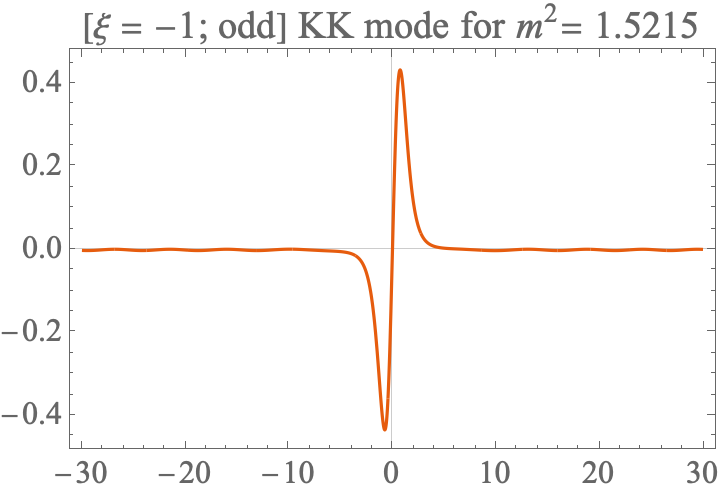} 
	\includegraphics[width=0.32\linewidth]{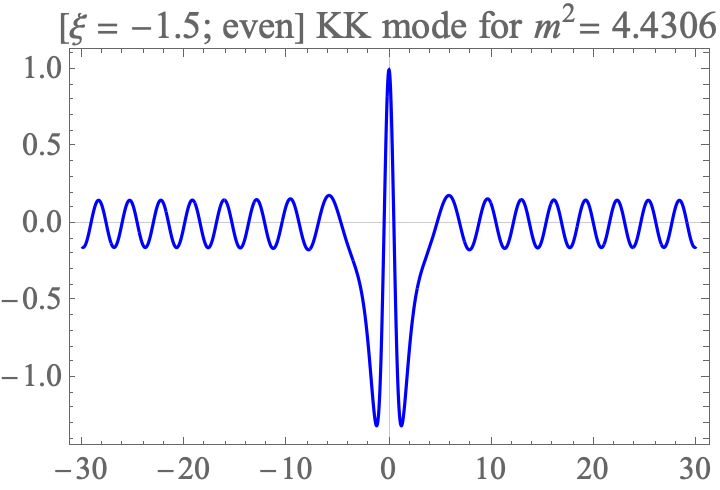} \\ \vspace{0.2cm} 
	\includegraphics[width=0.32\linewidth]{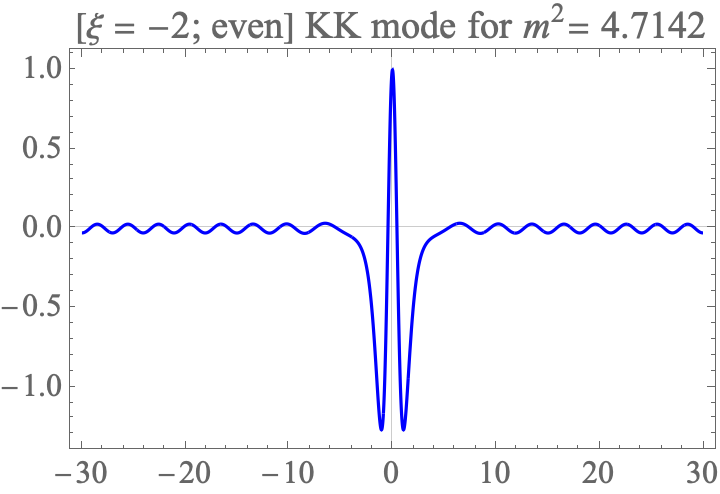}
	\includegraphics[width=0.32\linewidth]{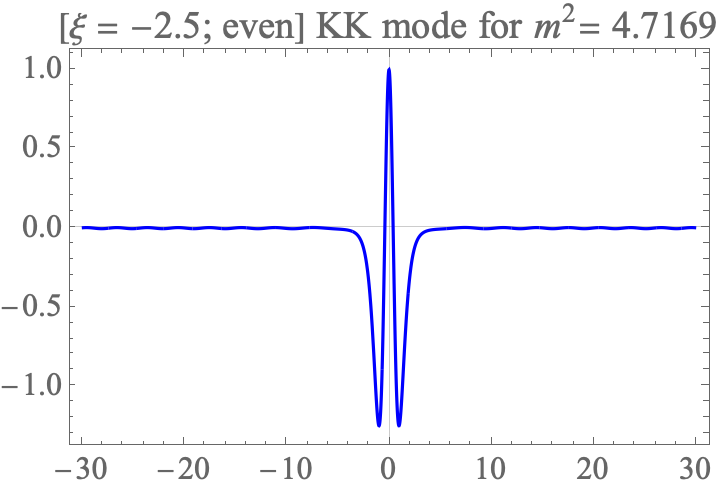}
	\includegraphics[width=0.32\linewidth]{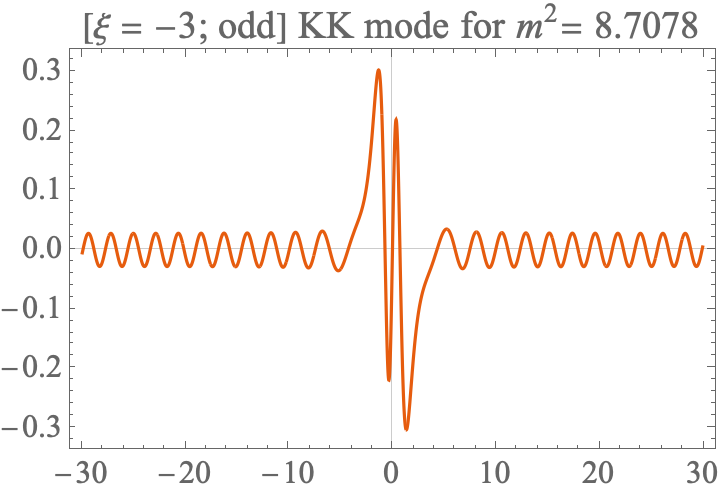} 
	\caption{The profile of the wave function for $\chi(z)$ resonances with different coupling constant $\xi$.}
	\label{fig:res}
\end{figure}

Resonances, or quasi-bound states, are defined in terms of the peak values of the normalized squared wave function at a specific position within the effective potential well \citep{Almeida2009}. In the resulting plots of $P(m^2)$ for some values of the coupling constant $\xi$, the peaks indicate the occurrence of resonant KK modes at the corresponding values of $m^2$. 
Some of wave function profiles corresponding to the resonant states with the high relative probabilities for several values of the coupling constant $\xi$ are presented in Figure \ref{fig:res}. 
These profiles indicate that resonances occur when the wave function amplitude inside the potential well is greater than that outside the well.
Higher values of $P(m^2)$ indicate a greater contrast between the wave function amplitudes inside and outside the potential well. 
A larger difference between these amplitudes can be associated with a longer period of confinement of the field in the vicinity of the brane before it eventually escapes into the extra dimension through quantum tunneling. 
To estimate the corresponding resonance lifetime $\tau$, the full width at half maximum (FWHM), denoted by $\Gamma$, is used which extracted from each resonance peak, given by $\tau\sim\Gamma^{-1}$. From Figure \ref{fig:potensial-probability}, the relative probabilities, KK mode energies, FWHM values, and corresponding lifetimes for each value of $\xi$ are summarized in Table \ref{tab:probability}. 
\begin{table}
	\centering
	\caption{The $m^2$, relative probability $P(m^2)$, width, and lifetime for resonances of scalar coupled nonminimally with different coupling constants $\xi$.}
	\label{tab:probability}	
	\begin{tabular}{clcccc}
		\toprule
		$\xi$ & parity \hspace{.1cm} & $m^2$  & $P(m^2)$ & FWHM ($\Gamma$)& lifetime ($\tau$) \\
		\midrule
		0.15
		& even & 0.06391 & 0.42919 & 0.052547 & 19.0305 \\
		\hline
		0.1
		& even & 0.07688 & 0.73930 & 0.017426 & 57.384 \\
		\hline
		0.05
		& even & 0.05226 & 0.90952 & 0.002608 & 383.379 \\ 
		\hline
		0
		& odd & 0.97636 & 0.19950 & 0.80550 & 1.24146 \\
		\hline
		-0.5 
		& odd & 1.5691 & 0.8172 & 0.07608 & 13.1437 \\
		& even & 2.8607 & 0.1983  & 1.94469 & 0.51422 \\
		\hline
		-1 
		& odd & 1.5215 & 0.9927  &0.002456& 407.111 \\
		& even & 3.7763 & 0.4364  & 0.490726 & 2.0378 \\
		\hline
		-1.5 
		& odd & 1.0685 & 0.9990 & 0.000014 & 72935.9 \\
		& even & 4.4306 & 0.8302  &0.125341 & 7.97822 \\
		& odd & 6.2725 & 0.2266  & 2.07859 & 0.481095 \\ % cek fwhm dan lifetime
		\hline
		-2 
		& even & 4.7142 & 0.9790  & 0.024937 & 40.1016 \\
		& odd & 7.2290 & 0.3764  & 0.875248 & 1.14253 \\
		\hline
		-2.5 
		& even & 4.7168 & 0.9964  & 0.003441 & 290.598 \\
		& odd & 8.0696 & 0.6280  & 0.365981 & 2.73238 \\
		& even & 10.1241 & 0.1884 & 6.02365 & 0.16601 \\
		\hline
		-3 
		& even & 4.52756 & 0.9991 & 0.000350 & 2859.57 \\
		& odd & 8.7078 & 0.8729  & 0.142633 & 7.01102 \\
		& even & 11.1294 & 0.2642  & 2.03324 & 0.491827 \\ % cek fwhm dan lifetime
		\hline
		-3.5
		& even & 4.19529 & 0.9997 & 0.000026 & 38172.5 \\
		& odd & 9.12149 & 0.97112 & 0.049272 & 20.2953 \\
		& even & 12.1056 & 0.38387 & 1.0813 & 0.924813 \\
		\hline
		-4
		& even & 3.75017 & 0.99990 & - & - \\
		& odd & 9.34724 & 0.99301 & 0.014644 & 68.2854 \\
		& even & 13.0063 & 0.56629 & 0.570289 & 1.7535 \\
		& odd & 15.5357 & 0.18468 & 5.71717 & 0.174912 \\
		\bottomrule
	\end{tabular}
\end{table}	
The lifetime $\tau$ for $\xi=-4$ (even mode with $m^2=3.75017$ and $P=0.99990$) is not presented because the relative probability $P$ is very close to 1 and the corresponding resonance peak has a narrow FWHM. This does not pose a fundamental problem, as it can be addressed by performing the numerical calculations with higher precision.

\begin{figure}
	\centering
	\includegraphics[width=0.4\linewidth]{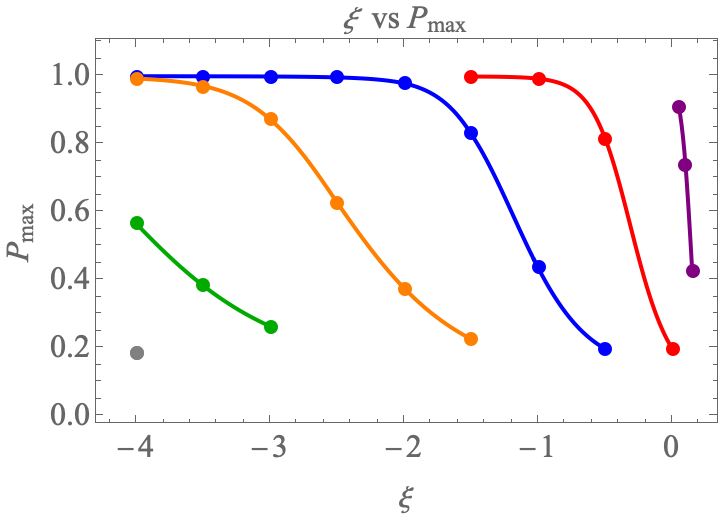} \hspace{0.2cm}
	\includegraphics[width=0.4\linewidth]{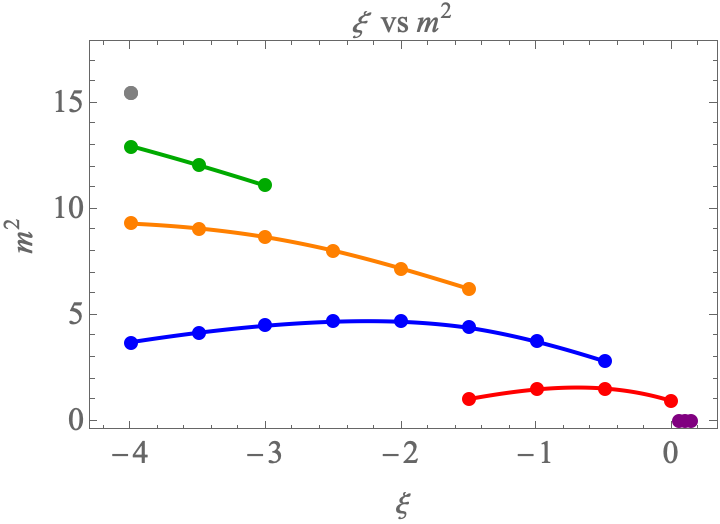}
	\caption{The relationship between the coupling constant $\xi$ and [left] the peaks relative probability and [right] their corresponding energies. The red and orange curves represent the first two peaks of $P$ and their associated energies for odd parity modes, whereas the purple, blue, and green curves for even parity modes.}
	\label{fig:pvsxi}
\end{figure}

\paragraph{Influence of coupling constant $\xi$ on $P_\text{max}$, $m^2$, and $\tau$}
As shown in Figure \ref{fig:potensial-probability} and Table \ref{tab:probability}, the influence of the coupling constant on the behavior of the probability peaks, denoted by $P_{\text{max}}$, is not yet clearly established. To obtain explicit relationships between $\xi$, the peaks of $P(m^2)$, and their corresponding energies, we classify the resonance peaks according to their respective modes and subsequently interpolate the data presented in Table \ref{tab:probability}. The resulting relationships are shown in Figure \ref{fig:pvsxi}.
The left panel of Figure \ref{fig:pvsxi} presents the plot of $\xi$ versus $P_{\text{max}}$, obtained by grouping the relative probability peaks for coupling constants in the range $-4\leq\xi\leq 0.15$. Within this range, at least five distinct modes can be identified. The purple (lower mode), blue, and green curves represents the even-parity modes. The red and orange curves represent the odd-parity modes. The grey data point represents a single data point for the third odd-parity mode, which can potentially be extended to larger values of $\xi$.

In addition to the saturation behavior of the relative probability, the mass-squared spectrum $m^2(\xi)$ exhibits a hierarchical structure in which odd- and even-parity modes alternate with increasing excitation levels. The sequence begins with the first even-parity mode (purple), followed by the first odd-parity mode (red), the second even-parity mode (blue), the second odd-parity mode (orange), the third even-parity mode (green), and so forth, as illustrated in the right panel of Figure \ref{fig:pvsxi}. Each mode branch exhibits a characteristic dome-shaped curve. Initially, $m^2$ increases as the potential barriers develop, allowing the system to support resonant states with higher excitation energies. However, beyond a certain maximum point, the resonant mass decreases as the potential well becomes sufficiently deep, drawing the quasi-bound state energy levels toward the bound-state threshold.	
Meanwhile, for a fixed value of $\xi$, higher excited modes possess larger mass eigenvalues and are located closer to the peaks of the potential barriers. Consequently, they escape into the extra dimension more rapidly through tunneling, resulting in substantially lower relative probabilities than those of the lower-lying modes. 
	
\begin{figure}
	\centering
	\includegraphics[width=0.4\linewidth]{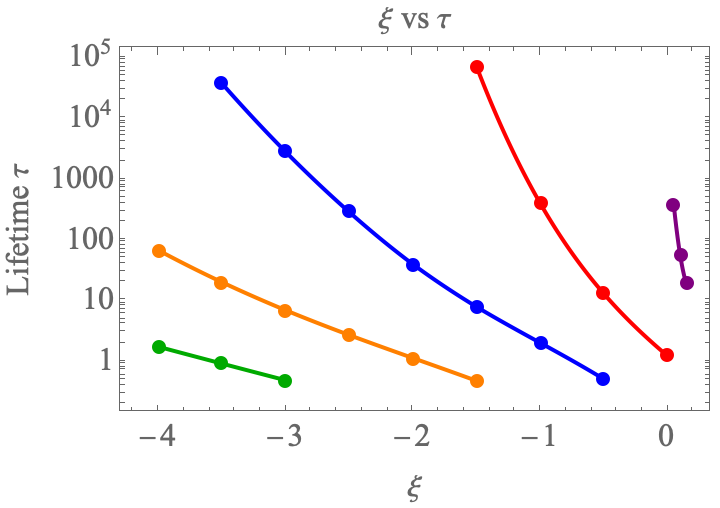}
	\caption{Evolution of the resonance lifetime $\tau$ with respect to the coupling constant $\xi$. The purple, blue, and green curves represent even-parity modes. The red and orange curves represent odd-parity modes.}
	\label{fig:lifetime-vs-xi}
\end{figure}

Furthermore, based on the data in Table \ref{tab:probability}, the relationship between the coupling constant and the resonance lifetimes of these modes is presented in Figure \ref{fig:lifetime-vs-xi}. To accommodate the sharp increase in the resonance lifetime as the resonance peaks become narrower, a logarithmic scale is used for $\tau$.
In the lowest mode, an increase in $\xi$ results in a more rapid increase in lifetime compared to higher modes.
 
\begin{figure}
 	\centering
 	\includegraphics[width=0.45\linewidth]{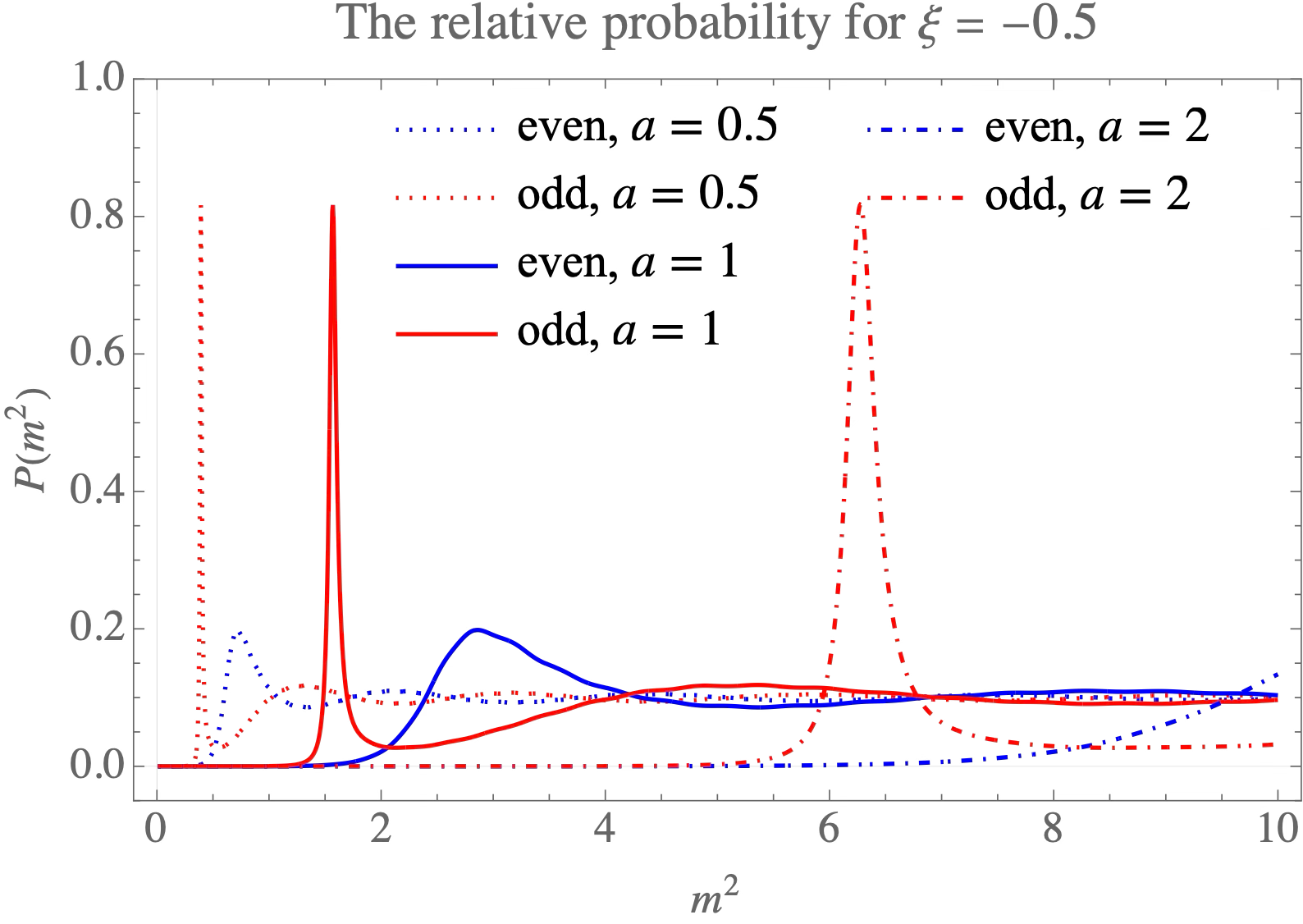}
 	\caption{The shapes of the potential $U(z)$ and the relative probability $P(m^2)$ for some different values of $a$.}
 	\label{fig:a1a05xi-05}
 \end{figure}

 \paragraph{Influence of parameter $a$} 	
 As the parameter $a$ decreases, the potential well becomes shallower and wider, corresponding to a thicker brane. A wider potential well allows KK modes to remain localized on the brane for a longer period because it suppresses the tunneling of particles into the extra dimension. This behavior is consistent with the relative probability distributions shown in Figure \ref{fig:a1a05xi-05}. As $a$ decreases, the peak of $P(m^2)$ shifts toward lower values of the KK energy $m^2$, indicating resonances at lower energies. This shift results in a smaller value of $\Gamma$ and, consequently, a longer resonance lifetime $\tau$. The opposite behavior occurs as the parameter $a$ increases.

\section{Vector coupled nonminimally to gravity}
\subsection{Field equations}
We consider the action of a vector field, $A^M$, non-minimally coupled to gravity in a five-dimensional spacetime
\begin{equation}
	S_1 = \int d^5x \sqrt{g} \left(-\frac{1}{4} g^{MN} g^{RS} F_{MR} F_{NS} + {\lambda} R g^{MN} A_M A_N \right) ,
\end{equation}
where $\lambda$ denotes the coupling constant and $F_{MN} = \partial_M A_N - \partial_N A_M$ represents the five-dimensional field strength tensor. The vector field is decomposed such that $A_M (x^M) = \left(a_\mu (x^\mu) \alpha(z), \varphi (x^\mu) \zeta (z)\right)$, where the fifth component as a scalar. Consequently, the non-vanishing components of the field strength are $F_{\mu \rho} = \alpha (\partial_\mu a_\rho - \partial_\rho a_\mu) = \alpha f_{\mu \rho}$ for $\mu \neq \rho$, and $F_{\mu z} = \zeta \partial_\mu \varphi - a_\mu \partial_z \alpha$, with $f_{\mu \rho}$ corresponding to the field strength tensor confined to the four-dimensional brane.

Varying the action $S_1$ with respect to the gauge field $A_R$ yields the equation of motion for the nonminimally coupled vector field
\begin{equation}
	\frac{1}{\sqrt{g}} \partial_M \left(\sqrt{g} g^{MN} g^{RS} F_{NS} \right) + 2 \lambda R A^R = 0.
\end{equation}
Taking the divergence of this equation leads to
\begin{equation}
	\partial_R \left(\sqrt{g} R g^{PR} A_P \right) = 0,
\end{equation}
which can be explicitly expanded along the extra dimension as
\begin{equation}
	\partial_z \left(e^{3A} R \tilde{g}^{zz} A_z \right) + e^{3A} R \partial_\mu A^\mu = 0.
\end{equation}
The structure of this expression resembles the standard Lorentz gauge condition, $\partial_\mu a^\mu = 0$. Because the warp factor $A$ and the Ricci scalar $R$ depend exclusively on the extra dimensional coordinate $z$, imposing the Lorentz gauge is mathematically equivalent to the special case where $A_z = 0$. To maintain generality, we do not impose this restriction and instead preserve the general form of $A_z$. Furthermore, the brane components of the gauge field are decomposed into their transverse ($A_T^\mu$) and longitudinal ($A_L^\mu$) projections,
\begin{equation}
	A^\mu = A^\mu_T + A^\mu_L, \quad A_T^\mu = \left(\delta_\nu^\mu - \frac{\partial^\mu \partial_\nu}{\square} \right) A^\nu, \quad A^\mu_L = \frac{\partial^\mu \partial_\nu}{\square} A^\nu.
\end{equation}
By utilizing the identities $\partial_\mu F^{\mu\nu} = \square A_T^\nu$, $F^{z\mu} = \partial_z A_T^\mu + \partial_z A_L^\mu - \partial^\mu \Phi \equiv \partial_z A_T^\mu + F_L^{z\mu}$, and $F_L^{\mu z} = \frac{\partial^\mu}{\square} \partial_\nu F^{\nu z}$, the full field equation separates into two distinct expressions
\begin{equation}
	e^{A} \square A_T^\nu + \partial_z \left(e^A \partial_z A_T^\nu \right) + 2 \lambda e^{3A} R A_T^\nu + \partial_z \left(e^A F_L^{z\nu} \right) + 2 \lambda e^{3A} R A_L^\nu = 0
\end{equation}
and
\begin{equation}
	\partial_\mu F^{\mu z} + 2 \lambda R e^{2A} \tilde{g}^{zz} A_z = 0. 
\end{equation}
Combining these divergence relations simplifies the fourth term in the transverse equation to $\partial_z (e^A F_L^{z\nu}) = -2 \lambda e^{3A} R A_L^\nu$. This substitution successfully decouples the longitudinal modes, reducing the equation entirely to the transverse sector of the gauge field
\begin{equation}
	\square A_T^\nu + A' \partial_z A_T^\nu + \partial_z^2 A_T^\nu + 2 \lambda R e^{2A} A_T^\nu = 0.
\end{equation}
By applying the variable decomposition and enforcing the four-dimensional massive vector field constraint $\square a_T^\nu + m_a^2 a_T^\nu = 0$, we obtain the equation governing the extra dimensional profile,
\begin{equation}
	\alpha'' + A' \alpha' - \left(m_a^2 - 2 \lambda R\right) \alpha = 0.
\end{equation}
To cast this into a standard Schrödinger-like form, we redefine the wave function as $\tilde{\alpha} = e^{A/2} \alpha$. Substituting the explicit expression for the Ricci scalar (\ref{Ricci-z}), the equation transforms into
\begin{equation}\label{36}
	\left[-\partial_z^2 + U_1 (z) \right] \tilde{\alpha} (z) = m_a^2 \tilde{\alpha} (z) ,
\end{equation}
with the corresponding effective potential defined as
\begin{equation}
	U_1(z) = \left(\frac{1}{2} + 16 \lambda\right) A'' + \left(\frac{1}{4} + 24 \lambda \right) A'^2.
\end{equation}
Similarly, by introducing the field transformation $\tilde{\zeta}(z) = e^{\frac{1}{2} A(z)} \zeta(z)$, the equation of motion for $\tilde{\zeta}(z)$ assumes an analogous Schrödinger-like form. The effective potential for this scalar mode is given by \citep{Alencar2014}
\begin{equation}
	U_\zeta(z) = \frac{1}{4} \left(3A' + (\ln R)' \right)^2 + \frac{1}{2} \left(3A'' + (\ln R)'' \right)^2 + \lambda R e^{2A} .
\end{equation}
In the asymptotic limit of large $z$, this potential closely converges to the behavior characteristic of the standard scalar effective potential.

For the field $\tilde{\zeta}$, considering the brane configuration described by the warp function (\ref{warp-z}), the effective potential $U_\zeta(z)$ resembles an infinite potential well with boundaries at $z=\pm 1/a$. The wave function cannot come through these potential walls, therefore the $\tilde{\zeta}$ field can be considered localized on the brane within the interval $- 1/a < z < 1/a$.
Since the field is not temporarily confined within the potential well and cannot escape to infinity through quantum tunneling, it does not exhibit resonance behavior.

\subsection{Resonances of vector-gravity}
\begin{figure}
	\centering
	\includegraphics[width=0.4\linewidth]{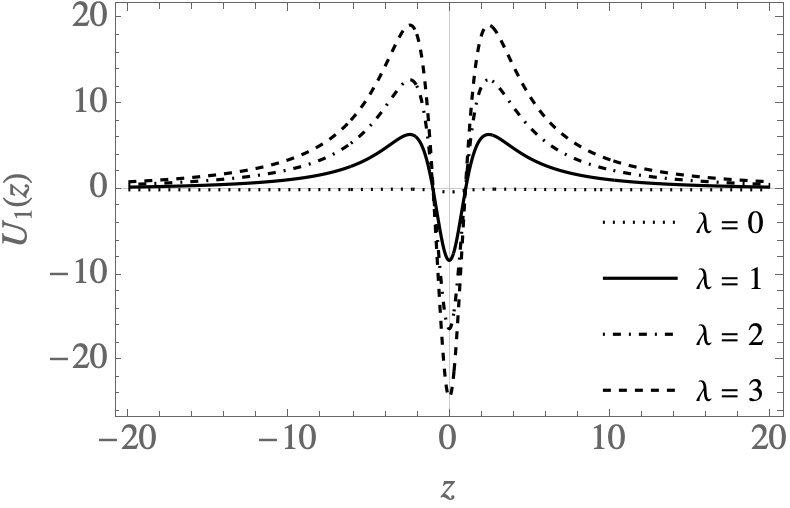}
	\caption{The effective potential $U_1(z)$ for some values of $\lambda$.}
	\label{fig:potensial-vektor}
\end{figure}

For the vector field $\tilde{\alpha}$, in the scalar brane configuration (\ref{warp-z}), the effective potential is
\begin{equation}\label{potensial-vektor-1}
	U_1(z) = \frac{2 a^2 \left((64 \lambda +1) a^2 z^2-64 \lambda -2\right)}{\left(a^2 z^2+4\right)^2} .
\end{equation}
This potential is a volcano shape, given in Figure \ref{fig:potensial-vektor}, thereby allowing for resonance. 
The peaks of the volcano-like potential, which dictate the effective thickness of the brane and the boundaries for field localization, are given by (for $a \neq 0$ and $\lambda > - 1/64$)
\begin{equation}
	U_\text{1,max} = \frac{a^2 (64\lambda + 1)^2}{640 \lambda + 12} \quad \text{at} \quad z = \pm \frac{1}{\vert{}a\vert{}} \sqrt{6 + \frac{2}{64 \lambda + 1}}.
\end{equation}

\begin{figure}
	\centering
	\includegraphics[width=0.32\linewidth]{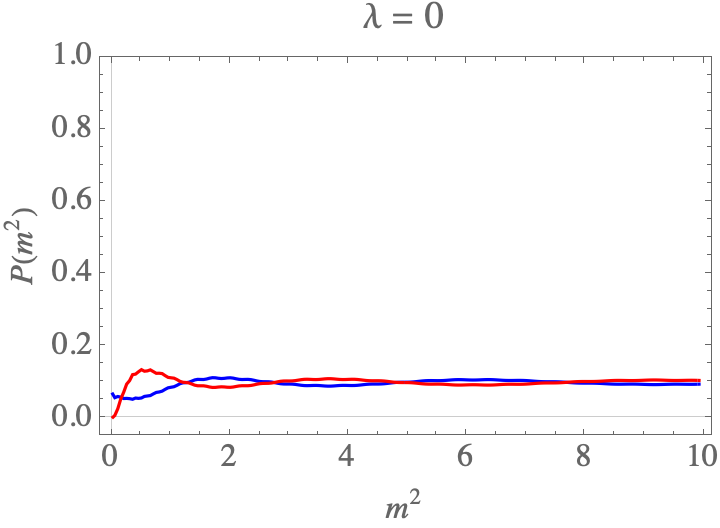}
	\includegraphics[width=0.32\linewidth]{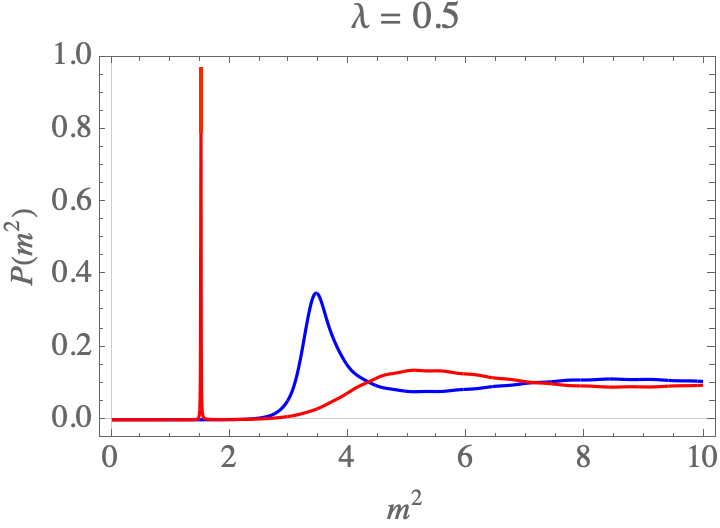}
	\includegraphics[width=0.32\linewidth]{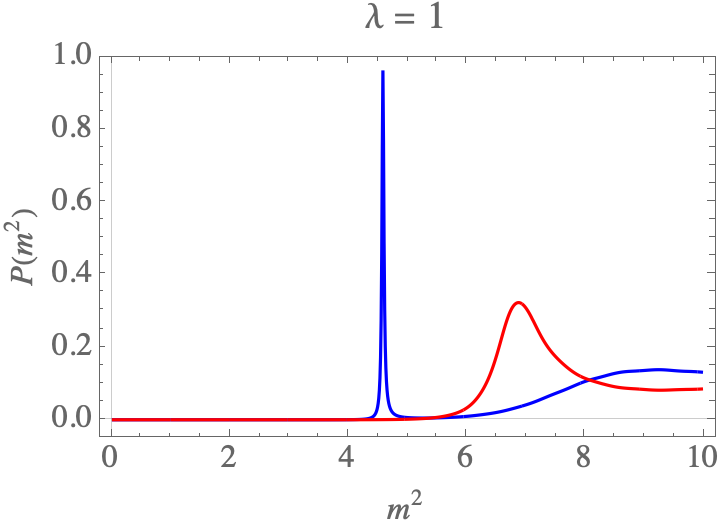} \\ \vspace{0.1cm}
	\includegraphics[width=0.32\linewidth]{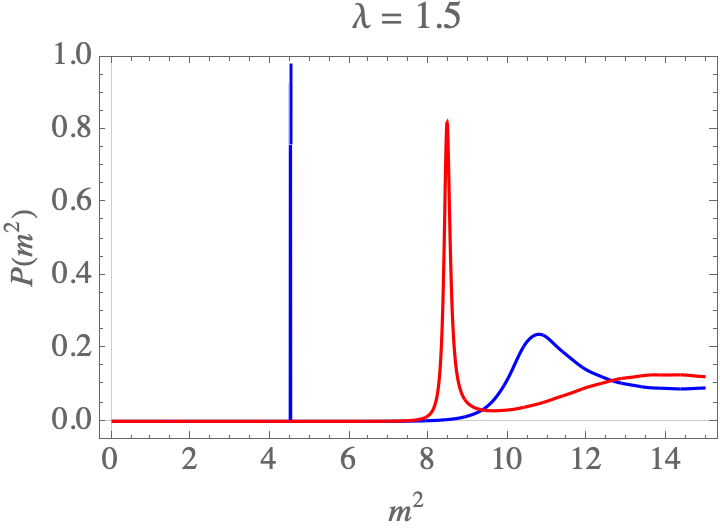}
	\includegraphics[width=0.32\linewidth]{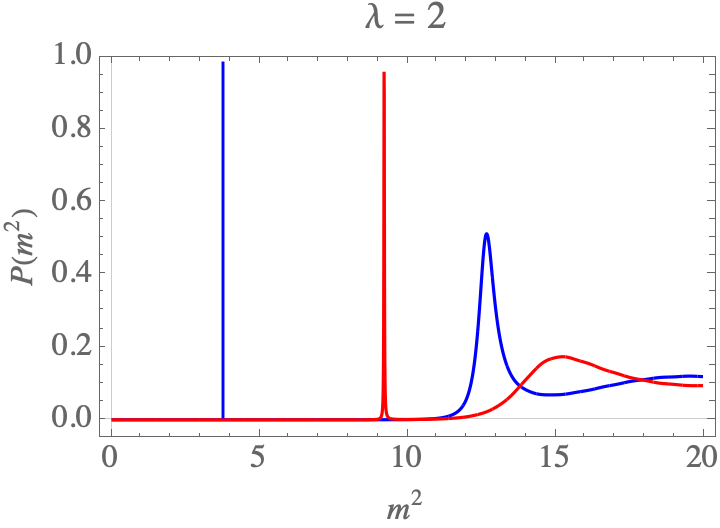} 
	\includegraphics[width=0.32\linewidth]{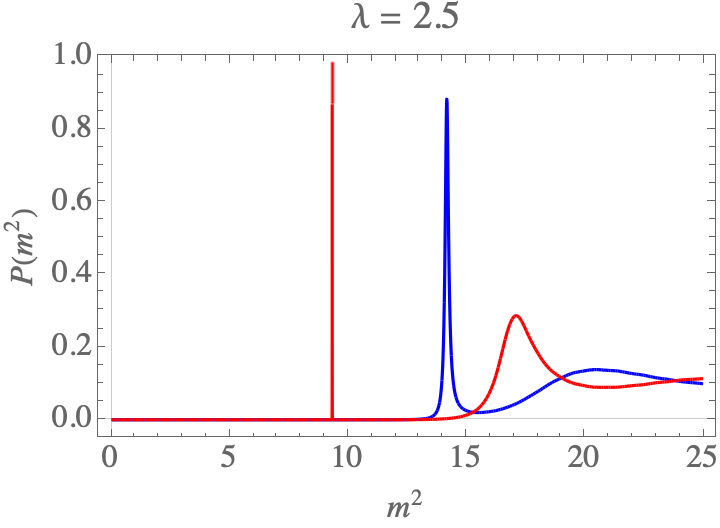} \\ \vspace{0.1cm}
	\includegraphics[width=0.32\linewidth]{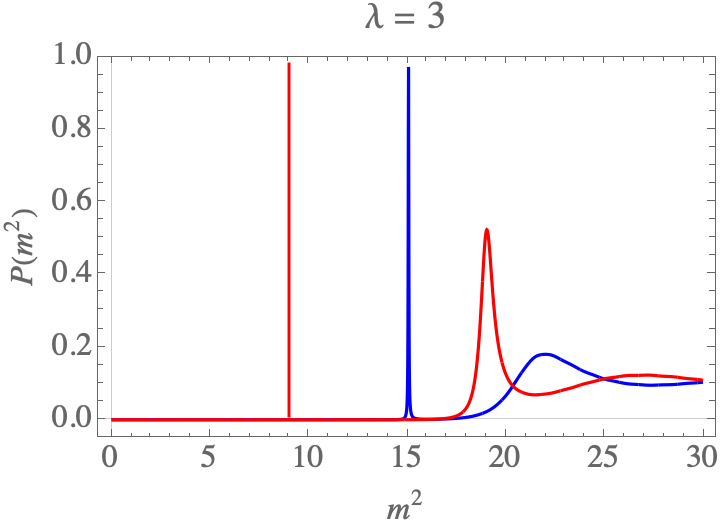} 
	\includegraphics[width=0.32\linewidth]{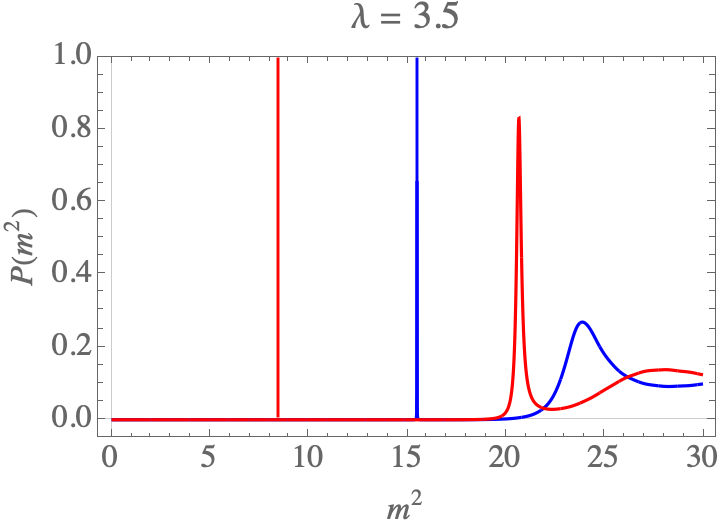} 
	\includegraphics[width=0.32\linewidth]{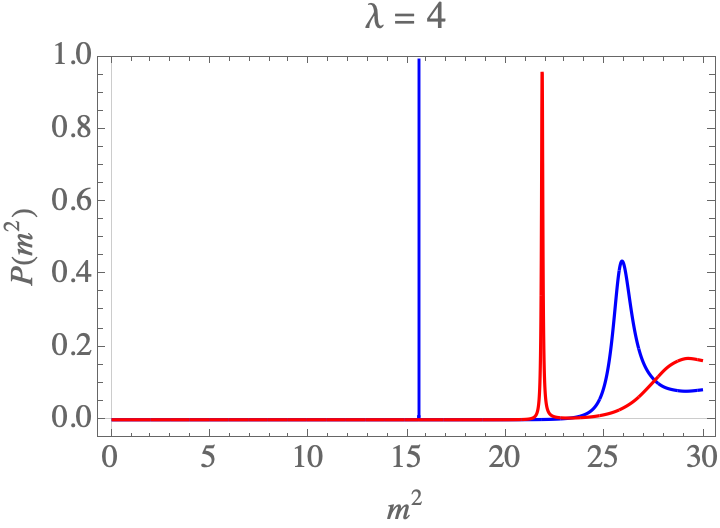}
	\caption{The relative probability $P(m^2)$ for different values of $\lambda$, where $a =1$. The blue curves for even parity and the red curves for odd parity functions.}
	\label{fig:P-vec}
\end{figure}

The structural form of the vector field equation (\ref{36}) with the effective potential (\ref{potensial-vektor-1}) is strictly analogous to the scalar field case, for $\lambda > -1/64$. Therefore, the resonant mass spectra are analyzed using the relative probability method, following the same procedure for scalar field. Because the effective potential $U_1(z)$ exhibits $\mathbb{Z}_2$ symmetry across the bulk, the wave function $\tilde{\alpha}(z)$ is evaluated numerically by decomposing it into distinct parity eigenstates. At the brane position ($z=0$), we impose the boundary conditions $\tilde{\alpha}(0) = 1$ and $\tilde{\alpha}'(0) = 0$ for the even-parity modes, while setting $\tilde{\alpha}(0) = 0$ and $\tilde{\alpha}'(0) = 1$ for the odd-parity modes.
For simplicity, we fix the geometric parameter $a = 1$.  
The resulting resonance profiles, plotting $P(m^2)$ as a function of the squared mass $m^2$ for different coupling values of $\lambda$, are presented in Figure \ref{fig:P-vec}.
We do not examine $-1/64 < \lambda < 0$ because this range does not exhibit any resonances.
The relative probabilities and corresponding KK mode energies for each value of $\lambda$ are summarized in Table \ref{tab:probability-1}.
\begin{table}[h]
	\centering
	\caption{The $m^2$, relative probability $P(m^2)$, width ($\Gamma$), and lifetime ($\tau$) for resonances of vector coupled nonminimally with different coupling constants $\lambda$.}
	\label{tab:probability-1}	
	\begin{tabular}{clcccc}
		\toprule
		$\lambda$ & parity \hspace{.1cm} & $m^2$  & $P(m^2)$ & $\Gamma$ & $\tau$ \\
		\midrule
		0 & odd & 0.65573 & 0.134181 & 0.655735 & 1.52501 \\
		\hline
		0.5 & odd & 1.51335 & 0.985352 & 0.006666 & 150.014 \\
		& even & 3.46357 & 0.349066 & 0.693030 & 1.44294 \\
		\hline
		1 & even & 4.59011 & 0.963095 & 0.039189 & 25.5176 \\
		& odd & 6.8833 & 0.322978 & 1.10389 & 0.905889 \\
		\hline
		1.5 
		& even & 4.52009 & 0.998681 & 0.000642 & 1557.58 \\
		& odd & 8.47339 & 0.81999 & 0.184473 & 5.42085 \\
		& even & 10.7845 & 0.238885 & 2.42483 & 0.4124 \\
		\hline
		2 
		& even & 3.80989 & 0.999875 & - & - \\ 
		& odd & 9.22182 & 0.990037 & 0.020377 & 49.0747 \\
		& even & 12.6857 & 0.512583 & 0.675019 & 1.48144 \\
		& odd & 15.2586 & 0.173761 & 6.66818 & 0.149966 \\
		\hline
		2.5 & odd & 9.33325 & 0.998961 & 0.001282 & 779.814 \\
		& even & 14.1754 & 0.883126 & 0.172836 & 5.78582 \\
		& odd & 17.1065 & 0.286796 & 2.12563 & 0.470449 \\
		& even & 20.4741 & 0.138316 & 12.5441 & 0.0797185 \\
		\hline
		3 & odd & 9.0273 & 0.999831 & 0.000052 & 19131.9 \\
		& even & 15.0679 & 0.987943 & 0.033691 & 29.6812 \\
		& odd & 19.0398 & 0.523906 & 0.794066 & 1.25934 \\
		& even & 22.016 & 0.180413 & 7.03368 & 0.142173 \\
		\hline
		3.5  & odd & 8.41459 & 0.999960 & - & - \\ % Cek lagi fwhm dan lifetime
		& even & 15.4983 & 0.998242 & 0.004835 & 206.817 \\
		& odd & 20.6654 & 0.831693 & 0.276448 & 3.61732 \\
		& even & 23.8818 & 0.269211 & 2.81798 & 0.354864 \\
		& odd & 28.0928 & 0.138094 & 10.4414 & 0.095773 \\
		\hline
		4 & even & 15.5924 & 0.999626 & 0.000547 & 1829.14 \\
		& odd & 21.8445 & 0.970798 & 0.082465 & 12.1263 \\
		& even & 25.8907 & 0.437339 & 1.26159 & 0.792648 \\
		& odd & 29.2707 & 0.169179 & 8.78687 & 0.113806 \\
		\bottomrule
	\end{tabular}
\end{table}
The lifetime values $\tau$ are not obtained for the cases with high relative probabilities, namely $\lambda=2$ (even mode, $m^2=3.80989$, $P=0.999875$) and $\lambda=3.5$ (odd mode, $m^2=8.41459$, $P=0.999960$). This occurs because, when $P$ approaches unity, the corresponding resonance peaks become very narrow, resulting in very small values of $\Gamma$ and consequently very large resonance lifetimes $\tau$. Therefore, accurately determining the FWHM often requires a finer numerical grid or higher computational precision. 

\paragraph{Influence of parameter $a$}
Since the effective potential $U_1(z)$ for the vector field has a profile similar to that of the scalar field, the parameter $a$ exhibits a similar influence on the barrier heights and potential well depths. As $a$ increases, the peaks of $P(m^2)$ shift toward higher KK mode energies ($m^2$) and become wider, corresponding to larger values of $\Gamma$. 

\begin{figure}
	\centering
	\includegraphics[width=0.45\linewidth]{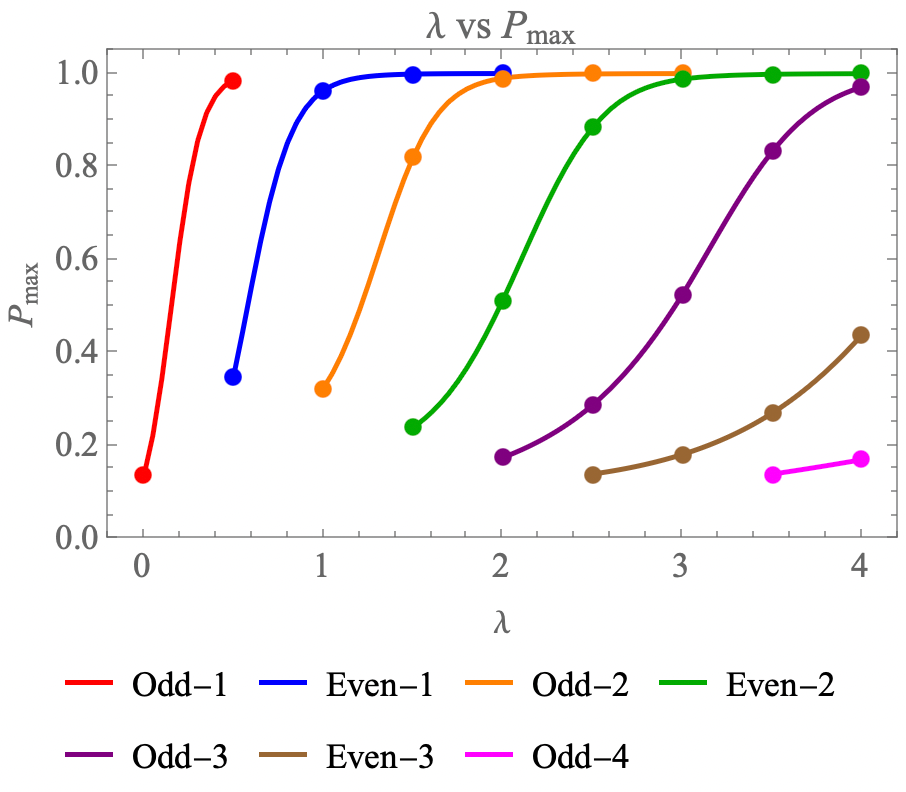} \hspace{0.1cm}
	\includegraphics[width=0.45\linewidth]{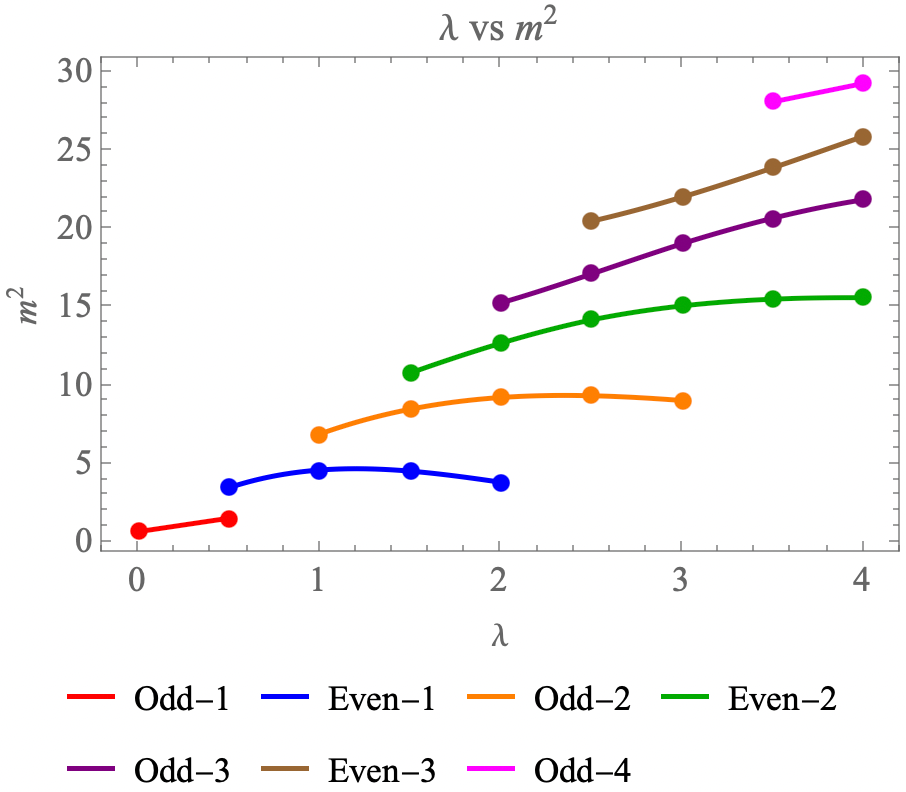}
	\caption{The relation between the coupling constant $\lambda$ and [left] the peaks relative probability and [right] their corresponding energies.}
	\label{fig:lambda-m2}
\end{figure}

\paragraph{Influence of coupling constant $\lambda$ on $P_\text{max}$, $m^2$, and $\tau$}
The relationships between the coupling constant $\lambda$ and the peaks of $P(m^2)$, and also the squared mass are presented in Figure \ref{fig:lambda-m2}. The curves are obtained by interpolating the resonance data for the vector KK modes listed in Table \ref{tab:probability-1}.
For the range $0\leq\lambda\leq 4$, at least seven resonant modes are identified, ranging from the first odd- and even-parity modes to the fourth odd-parity mode. 
Compared to the case of a scalar field with a relatively similar nonminimal coupling range, resonances and more modes occur in the vector field. This is because the potential wall is higher in the vector effective potential $U_1 (z)$ than in the scalar potential $U(z)$.

\begin{figure}
	\centering
	\includegraphics[width=0.45\linewidth]{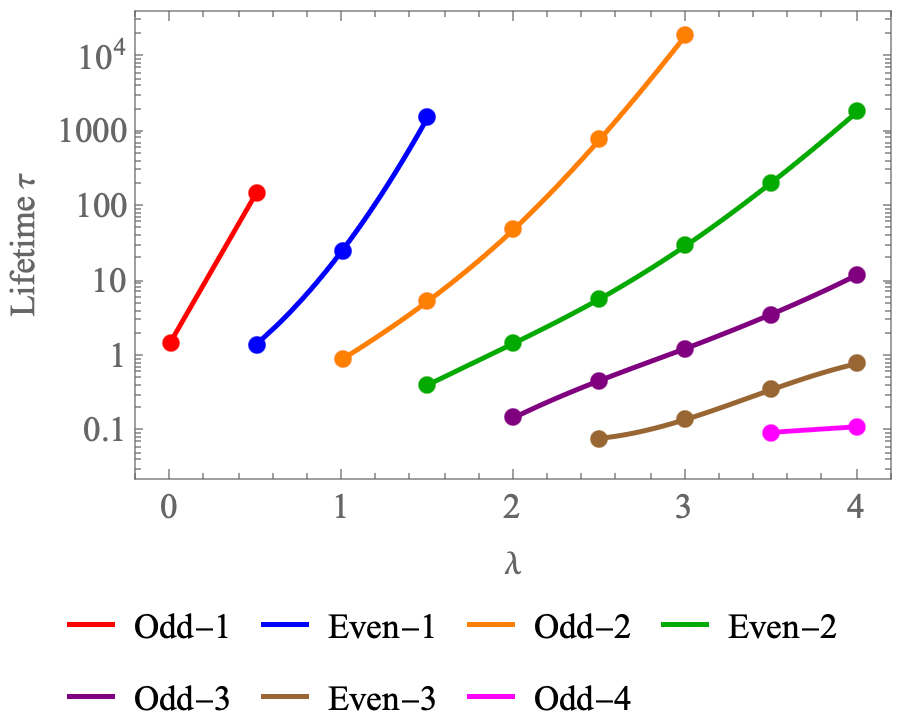}
	\caption{Evolution of the resonance lifetime $\tau$ with respect to the coupling constant $\lambda$.}
	\label{fig:lambda-tau}
\end{figure}

The influence of the coupling constant on the lifetime for each mode can be seen in Figure \ref{fig:lambda-tau}.
As mentioned previously, identifying the resonance peaks with higher numerical precision is expected to yield additional data points approaching the asymptotic limit $P_{\text{max}}\rightarrow 1$. Similarly, a more precise determination of the resonance lifetimes is expected to provide more data points corresponding to $\tau>10^3$.

\section{Spinor coupled nonminimally to gravity}	
\subsection{Field equations}
Considering a five-dimensional spinor field $\Psi (x^M)$ with nonminimal coupling to gravity. The action is given by
\begin{equation}
	S = \int d^5 x \sqrt{-g} \left(i \bar{\Psi} \Gamma^M D_M \Psi - \eta \bar{\Psi} R \Psi \right), 
\end{equation}
where $\Gamma^M$ are five-dimensional gamma matrices in a curved space, $D_M$ is a covariant derivative, and a coupling constant $\eta$. 
By varying the action with respect to $\bar{\Psi}$, the field equation is obtained,
\begin{equation}\label{41}
	i \Gamma^M D_M \Psi - \eta R \Psi = 0. 
\end{equation}
The covariant derivative is given by \citep{Liang2009,Oda2000}
\begin{equation}
	D_M = \partial_M + \omega_M ; \quad \text{where} \ \ \omega_M = \omega_\mu = -\frac{i}{2} A' \gamma_\mu \gamma_5 ,
\end{equation}
is non-zero spin connection, 
and $ \Gamma^M = \left(e^{-A} \gamma^\mu , -i e^{-A} \gamma^5 \right) $ are five-dimensional gamma matrices in a curved space. 
By applying them into (\ref{41}), the field equation is equivalent to
\begin{equation}\label{54}
	\left(i \gamma^\mu \partial_\mu + \gamma^5 (\partial_z + 2A') - \eta e^A R \right) \Psi = 0. 
\end{equation}
Considering the decomposition 
\begin{equation}\label{spinor-decomposition}
	\Psi (x^M) = \begin{pmatrix}
		\psi_L^{(1)} (x^\mu) P_L^{(1)} (z) \\
		\psi_L^{(2)} (x^\mu) P_L^{(2)} (z) \\
		\psi_R^{(1)} (x^\mu) P_R^{(1)} (z) \\
		\psi_R^{(2)} (x^\mu) P_R^{(2)} (z)
	\end{pmatrix} ,
\end{equation}
where the four-dimensional spinor $ \psi_{L,R} (x^\mu) $ obey the Dirac equation, $ i\gamma^\mu \partial_\mu \psi_{L,R} = m \psi_{R,L} $, and $ \gamma^5 \psi_L = - \psi_L $, $  \gamma^5 \psi_R = \psi_R $, the field equation (\ref{54}) becomes
\begin{subequations}\label{5.6}
	\begin{align}
		& \left( \partial_z + 2A' - \eta e^A R \right) P_{Rn} = -m_n P_{Ln}, \\
		& \left( \partial_z + 2A' + \eta e^A R \right) P_{Ln} = m_n P_{Rn}.
	\end{align}
\end{subequations}
By defining $\mathcal{P}_{L,R} = e^{2A} P_{L,R}$, the above equations can be rewritten in the Schr\"odinger-like equation for extra component of left- and right-handed spinor fields,
\begin{equation}\label{schrodinger-spinor}
	\left[-\partial_z^2 + U_{L,R} (z) \right] \mathcal{P}_{L,R} (z) = m^2 \mathcal{P}_{L,R} (z) ,
\end{equation}
where the left- and right-handed effective potentials are
\begin{align}
	U_{L} & = \eta^2 e^{2A} R^2 - \eta e^{A} (R' + A'R),  \\
	U_{R} & = \eta^2 e^{2A} R^2 + \eta e^{A} (R' + A'R) .
\end{align}
For the brane configuration characterized by the warp factors in (\ref{warp-z}) and (\ref{warp-2}) and the Ricci scalar expressed in the $z$-coordinate (\ref{Ricci-z}), the effective potential takes the form
\begin{align}
	\text{Model 1: } & U_L (z) = \frac{32 a^4 \eta  \left(8 a^4 \eta  z^4-16 a^2 \eta  z^2+8 \eta -5 z\right)}{\left(a^2 z^2+4\right)^2}, \label{potential-spinor} \\
	\text{Model 2: } & U_L (z)= \frac{4 a^4 \eta}{\left(a^2 z^2+q^2\right)^3} \left( 4 \eta \left( 5 a^2 z^2 - 2 q^2 \right)^2 + qz \left(5 a^2 z^2 - 16 q^2 \right) \sqrt{\frac{a^2 z^2}{q^2}+1} \right), \label{potensial-spinor-2}
\end{align}
and $U_R (z) = \left. U_L (z) \right|_{\eta \rightarrow -\eta}$. 
This effective potential is asymmetric with respect to the extra coordinate $z$. Consequently, the numerical approach based on imposing initial conditions that assume even- and odd-parity wave functions is no longer applicable. 

\subsection{Transfer matrix method}
In this spinor-gravity system, the effective potential is asymmetric with respect to the extra dimensional coordinate $z$. Then, the relative probability method is not suitable for resonance analysis in this case, as it relies on specific initial conditions when determining the field solutions. An alternative approach for investigating resonances in such a system is the transfer matrix method \citep{Landim2011,Landim2012}. Rather than characterizing resonances in terms of spatial localization probabilities, this method describes the system as a quantum scattering process. It calculates the transfer matrix across successive segments of the effective potential to determine the transmission coefficient. Peaks in the transmission coefficient indicate the probability of a plane wave passing through the brane potential, thereby signaling the existence of resonant states. The method evaluates wave transmission from one asymptotic boundary to the other without requiring the specification of initial conditions at the origin ($z=0$). Therefore, it provides a general approach applicable to arbitrary potential profiles, including both symmetric and asymmetric brane configurations \citep{Du2013}.

The transfer matrix method is a standard approach for solving quantum scattering problems based on the asymptotic behavior of the wave function. When the effective potential approaches constant values, $U_{L,R}(z\rightarrow\pm\infty)$, the wave functions in the two asymptotic regions take the form of plane waves, $e^{\pm ik_\pm z}$, where $k_\pm$ are determined by the corresponding asymptotic values of the potential on each side. Based on these asymptotic solutions, the incident, reflected, and transmitted wave components can be defined. These three components provide the basis for constructing the transfer matrix and calculating the transmission coefficient.

For Model 1, the asymptotic behavior of the effective potential for the spinor-gravity system in equation (\ref{potential-spinor}) at large $z$ (where $s\approx z\rightarrow\pm\infty$) is  $V_\text{asymp}\approx U_L(z\rightarrow\pm s) = 256 a^4 \eta^2$. 
Since the potential approaches a nonzero constant as $z\rightarrow\pm\infty$, massive KK modes can propagate through the asymptotic regions only when their squared masses satisfy $m^2 > V_\text{asymp}$. The corresponding asymptotic wave number is therefore
$k_0 = \sqrt{m^2-256a^4\eta^2}$. 
Based on the field equation (\ref{schrodinger-spinor}), the extra dimensional interval from $-s$ to $+s$ is divided into $N$ small segments, each with a width of $\Delta z=2s/N$. Within each segment $j$-th, the potential is approximated as a constant, $V_j=U_L(z_j)$, yielding the corresponding local wave number $k_j=\sqrt{m^2-V_j}$.
The wave function within the $j$-th segment is expressed as a superposition of right- and left-propagating waves, 
\begin{equation} 
	\mathcal{P}_j (z) = A_j e^{i k_j (z - z_{j-1})} + B_j e^{-i k_j (z - z_{j-1})} . 
\end{equation}
By imposing the continuity conditions on the wave function $\mathcal{P}(z)$ and its first derivative $\mathcal{P}'(z)$ at each interface between adjacent segments, we obtain the local transfer matrix $M_j$, which relates the wave amplitudes in segment $j$ to those in segment $j+1$, 
\begin{equation}
	\begin{pmatrix} 
		A_{j+1} \\ B_{j+1} 
	\end{pmatrix} 
	= M_{j} 
	\begin{pmatrix} 
		A_j \\ B_j 
	\end{pmatrix} . 
\end{equation}
The elements of the local transfer matrix $M_j$ are given by
\begin{equation} 
	M_j = \frac{1}{2 k_{j+1}} 
	\begin{pmatrix} 
		(k_{j+1} + k_j) e^{i k_j \Delta z} & (k_{j+1} - k_j) e^{-i k_j \Delta z} \\ 
		(k_{j+1} - k_j) e^{i k_j \Delta z} & (k_{j+1} + k_j) e^{-i k_j \Delta z} 
	\end{pmatrix} . 
\end{equation}
The total transfer matrix $(M_{\text{total}})$ connecting the left and right asymptotic regions is obtained by multiplying all the local transfer matrices,
$M_{\text{total}} = \prod_{n=0}^N M_n$. 
The transmission coefficient ($T$), which represents the transmission probability, is determined from the element in the second row and second column of the total transfer matrix, $M_{22}$, as
$T(m)=\frac{1}{|M_{22}|^2}$.
Resonance peaks are identified by values of the transmission coefficient approaching unity, $T\rightarrow 1$.

\subsection{Model 1}\label{ss-spinor-1}
\begin{figure}
	\centering
	\includegraphics[width=0.4\linewidth]{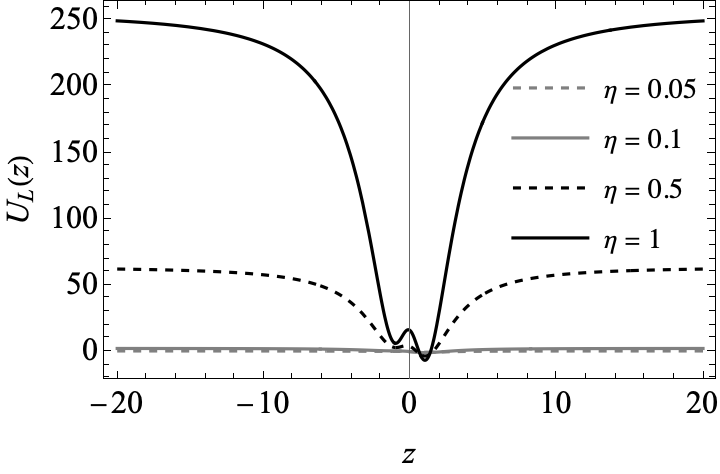}\hspace{0.2cm}
	\includegraphics[width=0.4\linewidth]{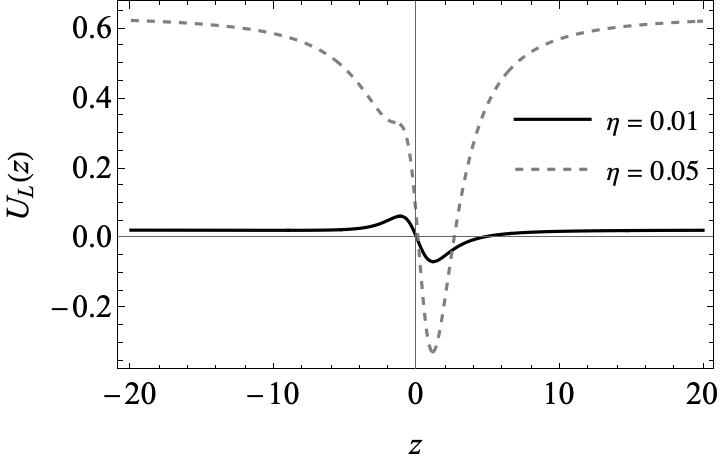}
	\caption{The effective potential $U_L(z)$ from model 1, for some different constants $\eta$.}
	\label{fig:potensial-spinor-1}
\end{figure}

The influence of the coupling constant $\eta$ on the effective potential $U_L(z)$ in equation (\ref{potential-spinor}) is illustrated in Figure \ref{fig:potensial-spinor-1} for several values of $\eta = 0.05, 0.1, 0.5, 1$. 
As shown in the figure, the effective potential exhibits an asymmetric well-shaped profile. As $\eta$ increases, the potential well becomes deeper, accompanied by an increase in the asymptotic potential value $V_\text{asymp}$. For smaller values of $\eta$, the potential becomes more asymmetric, with a barrier appearing on one side of the well. In the minimally coupled case ($\eta=0$), the effective potential vanishes throughout the extra dimension, indicating that the spinor field cannot be naturally localized on the brane in the absence of nonminimal coupling.

\begin{figure}
	\centering
	\includegraphics[width=0.4\linewidth]{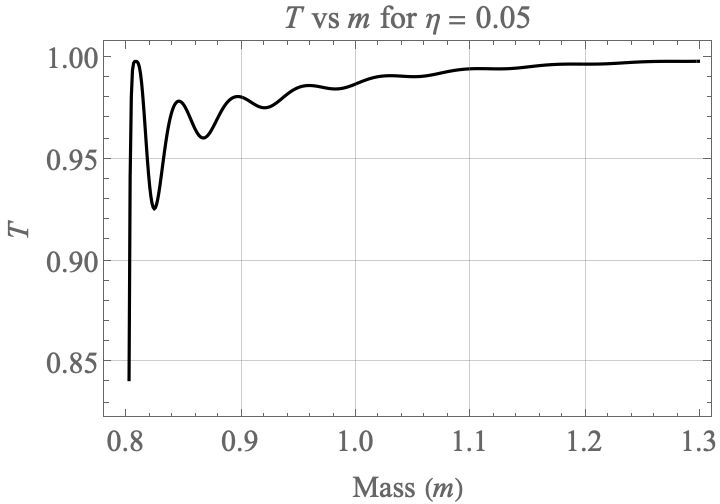} \hspace{0.2cm}
	\includegraphics[width=0.4\linewidth]{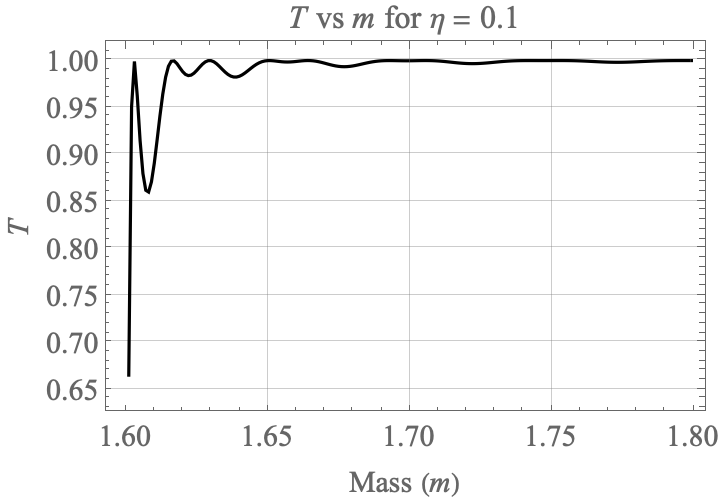} \\ \vspace{0.2cm}
	\includegraphics[width=0.4\linewidth]{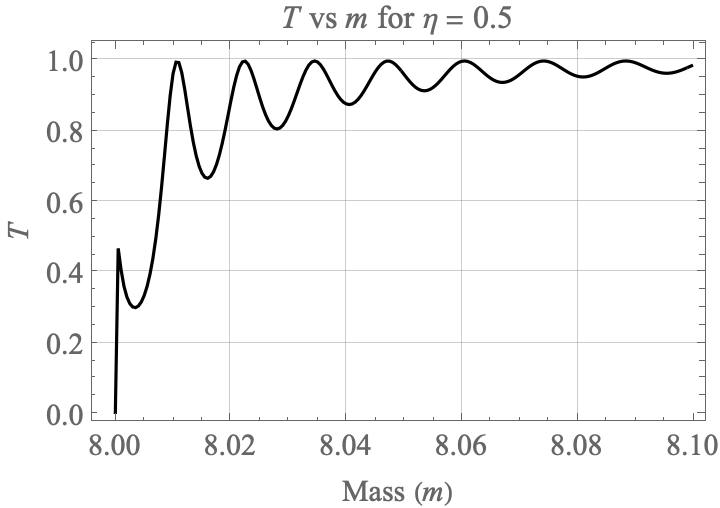} \hspace{0.2cm}
	\includegraphics[width=0.4\linewidth]{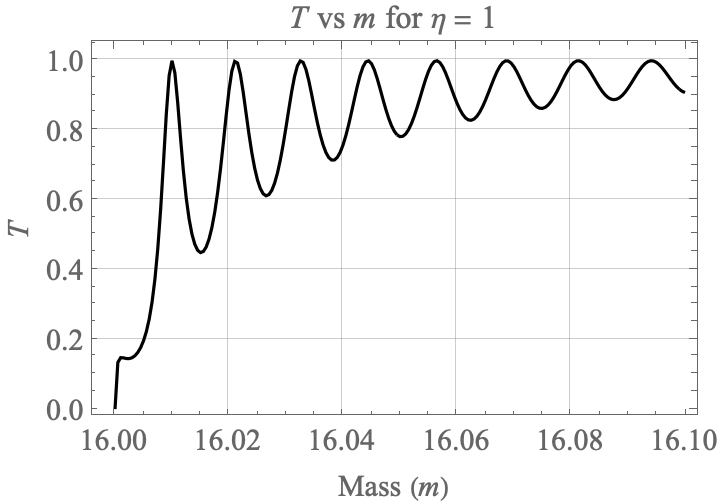}
	\caption{Transmission coefficient of spinor field for $a=1$ and different coupling constants.}
	\label{fig:spinor-res}
\end{figure}

Using the transfer matrix method, we obtain the transmission coefficient as a function of the KK mass squared ($m^2$) for several values of the coupling constant $\eta$, as shown in Figure \ref{fig:spinor-res}. 
Rather than exhibiting narrow peaks characteristic of sharp quasi-bound resonances, the transmission curves generally display smooth oscillations resulting from wave scattering and interference. This behavior arises because the effective potential forms an asymmetric well without barriers rising above the asymptotic potential $V_\text{asymp}$, so waves are not strongly confined long enough to remain trapped before escaping.

By contrast, sharp resonance peaks typically require continuum modes with $V_\text{asymp} < m^2 < V_\text{max}$ to be temporarily trapped within a potential well bounded by barriers of height $V_\text{max} > V_\text{asymp}$ before escaping via quantum tunneling. Higher and wider barriers lower the tunneling transmission probability through the walls, increasing the number of reflections inside the well. Only at specific values of $m^2$, where successive reflections interfere constructively ($\Delta \varphi = 2 \pi n$), does transmission undergo a pronounced enhancement, yielding narrow, needle-like resonance peaks with small linewidth $\Gamma \rightarrow 0$ and a correspondingly long resonance lifetime, $\tau \propto \Gamma^{-1} \rightarrow \infty$. 

\subsection{Model 2: Resonances of spinor-gravity}
\begin{figure}
	\centering
	\includegraphics[width=0.4\linewidth]{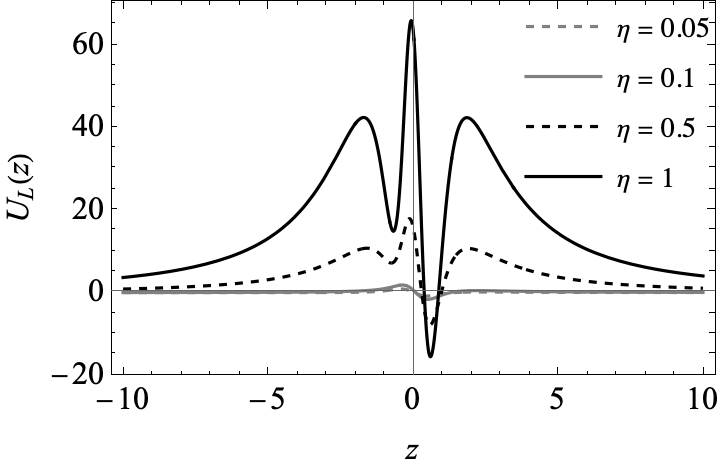}\hspace{0.2cm}
	\includegraphics[width=0.4\linewidth]{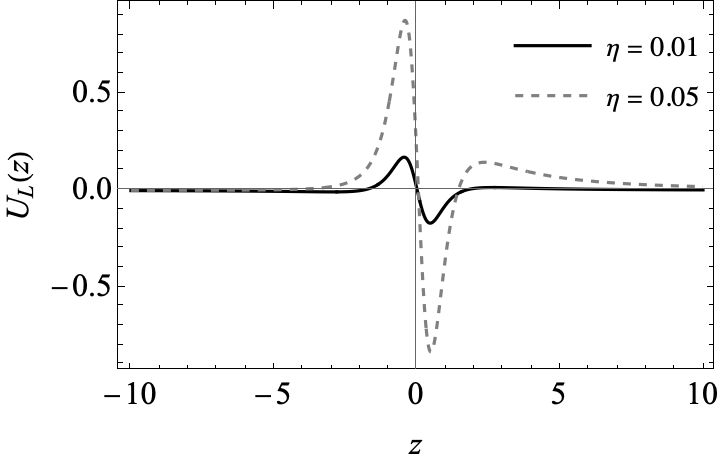}
	\caption{The effective potential $U_L(z)$ from model 2, for some different constants $\eta$.}
	\label{fig:potensial-spinor-2}
\end{figure}

\begin{figure}[h!]
	\centering
	\includegraphics[width=0.4\linewidth]{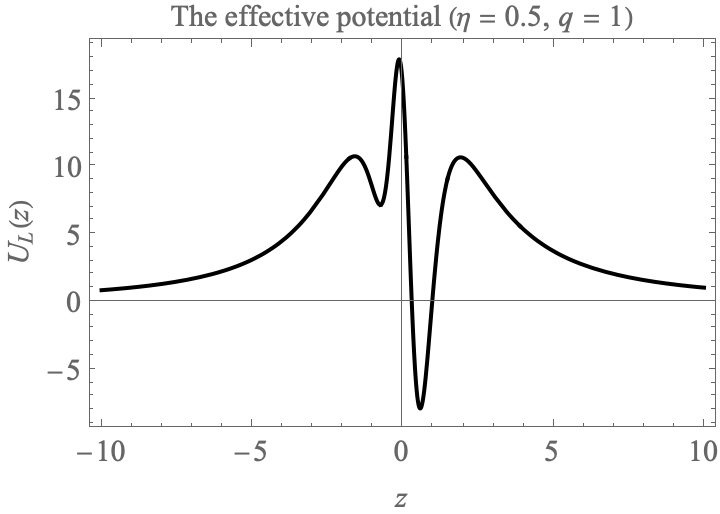} \hspace{0.2cm}
	\includegraphics[width=0.4\linewidth]{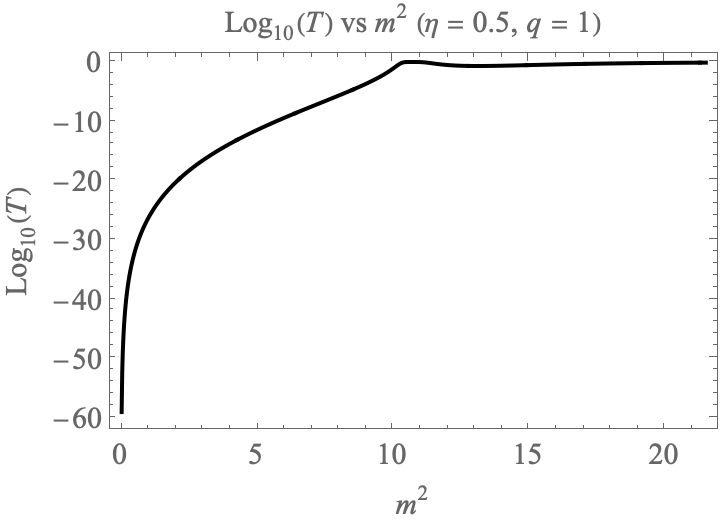} \\ \vspace{0.2cm}
	\includegraphics[width=0.4\linewidth]{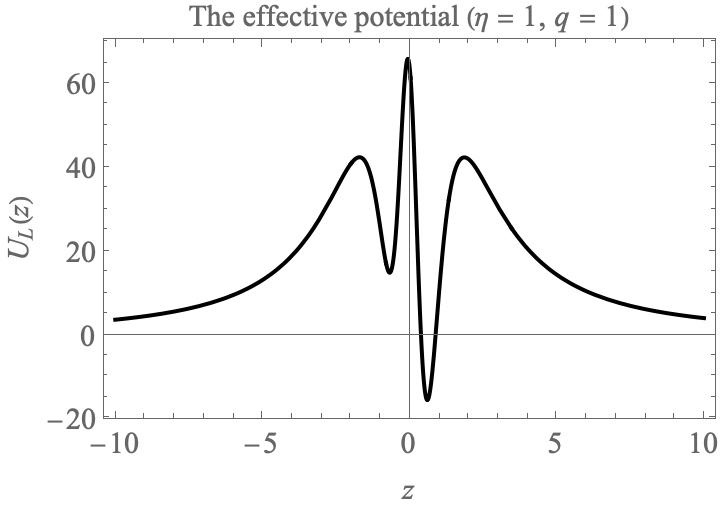} \hspace{0.2cm}
	\includegraphics[width=0.4\linewidth]{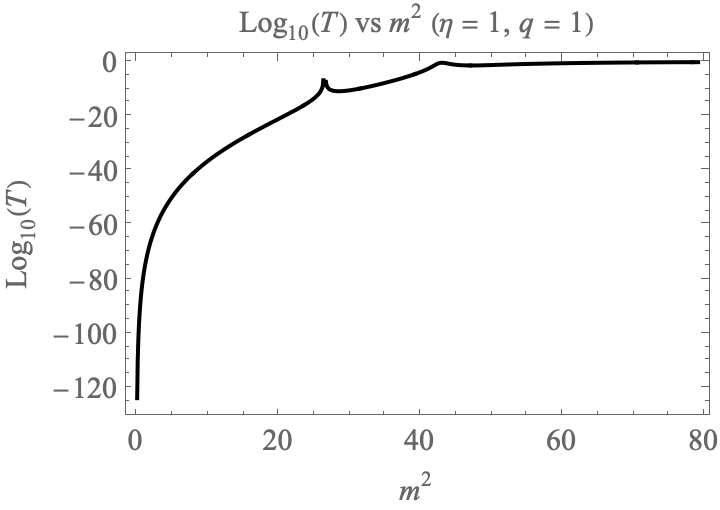}\\ \vspace{0.2cm}
	\includegraphics[width=0.4\linewidth]{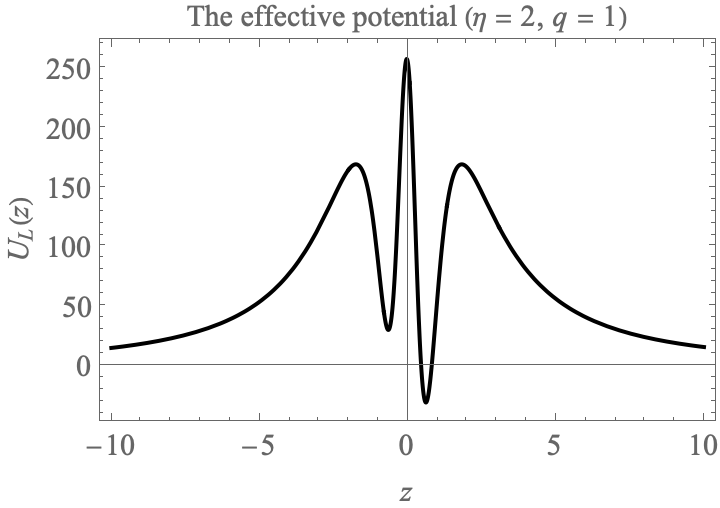} \hspace{0.2cm}
	\includegraphics[width=0.4\linewidth]{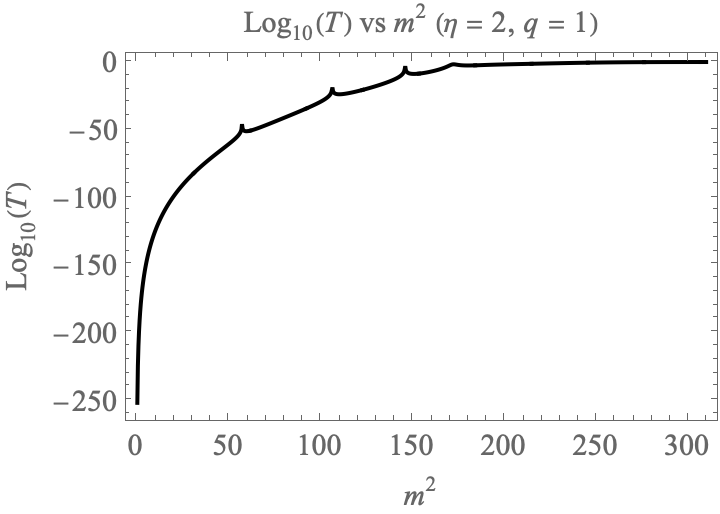}\\ \vspace{0.2cm}
	\includegraphics[width=0.4\linewidth]{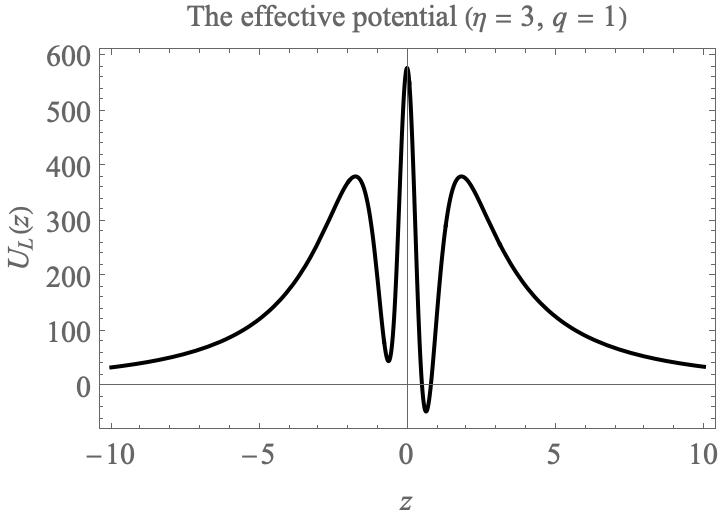} \hspace{0.2cm}
	\includegraphics[width=0.4\linewidth]{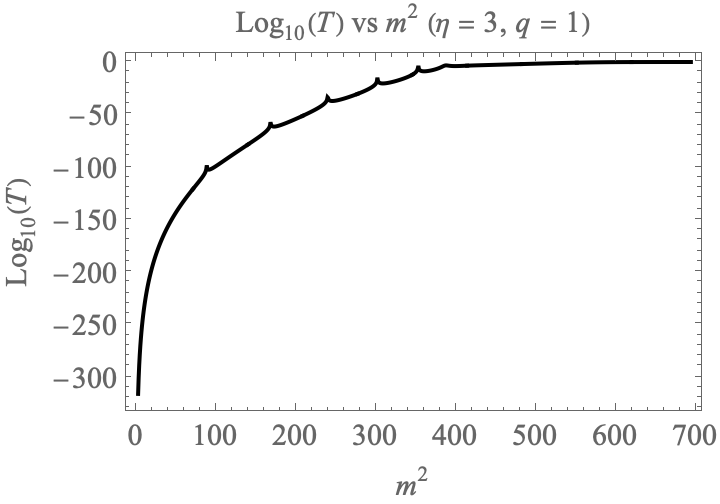}
	\caption{The logarithm for the KK modes of the spinor field on model 2 with different coupling constants $\eta$.}
	\label{fig:res-spinor2-05}
\end{figure}

The effective potential in the spinor field equation for Model 2 is illustrated in Figure \ref{fig:potensial-spinor-2}.
As shown in the figure, increasing $\eta$ makes the barriers on both outer sides of the potential more pronounced and produces two potential wells located at finite distances from the origin. Conversely, as $\eta$ decreases, one of the potential barriers becomes more flattened, and $U_L$ eventually vanishes when $\eta=0$. Increasing the parameter $q$ results in a broader potential profile with lower barriers.
In the asymptotic region, the effective potential $U_L(z)$ approaches the following value as $z\rightarrow\pm\infty$, 
\begin{equation}
	V_\text{asymp} = \frac{20 \eta (20a^2 \eta + a)}{z^2}.
\end{equation}
Similarly, using the transfer matrix method, we obtain the relationship between $\log_{10}(T)$ and $m^2$ for several values of $\eta$, with $q=1$, as shown in Figure \ref{fig:res-spinor2-05}. 
The peaks in the $\log_{10}(T)$ curves indicate the occurrence of resonant states. 
As illustrated in Figure \ref{fig:res-spinor2-05}, increasing $\eta$ makes the potential barriers and wells more higher and deeper. Furthermore, larger values of $\eta$ lead to a greater number of resonances over an increasingly wider energy range. In contrast, the parameter $q$ does not affect the number of resonance peaks. 

\section{Conclusions}
One of the important aspects of braneworld theory is the behavior of matter fields within the brane. Ideally, matter fields should be confined to the brane. In most thick brane scenarios, the zero modes of matter fields are known to be localized on the brane. However, massive KK modes generally do not satisfy the localization conditions. In the present study, we consider matter fields that are nonminimally coupled to gravity through the Ricci scalar. By examining the asymptotic behavior of the fields at large values of $z$, the scalar and vector zero modes satisfy the localization conditions \citep{Rohman2024}. In contrast, the KK modes are not localized on the brane and may instead leak into the bulk and propagate along the extra dimension. This possibility can be investigated through resonance analysis.

For the scalar and vector fields, we analyze the probability of finding the matter fields within a finite region surrounding the brane, which is characterized by the relative probability. By considering a thick brane with a specific geometrical configuration (\ref{warp-z}), a one-dimensional Schr\"odinger-like equation with a volcano-shaped effective potential is obtained. This potential vanishes as $z\rightarrow\pm\infty$ and features a potential well at the origin, bounded by potential barriers of finite width. Such a potential profile can temporarily confine massive KK modes before they escape through the potential barriers, thereby allowing the possibility of resonant states on the brane. The parameters governing the geometry of the effective potential include the parameter $a$ and the coupling constants $\xi$ and $\lambda$ for the scalar and vector fields, respectively. A decrease in $a$ results in a shallower potential well and wider barriers. Consequently, the peaks of $P(m^2)$ shift toward lower resonant energies, leading to longer resonance lifetimes. 

For the scalar field, the coupling constant $\xi$ affects the effective potential and then the resonance properties of the field. 
The relative probabilities of scalar KK modes for various values of the coupling constant are presented in Figure \ref{fig:a1a05xi-05}. Despite numerical considerations, such as the resolution of the probability distributions, more negative values of $\xi$ generally lead to higher peaks in $P(m^2)$, approaching $P_{\text{max}}\rightarrow 1$ for a particular KK mode, as illustrated in Figure \ref{fig:pvsxi}. The corresponding parameters, including the FWHM and resonance lifetime $\tau$ for each peak, are presented in Table \ref{tab:probability}. The relation of $\xi$ vs $P_\text{max}$ and $\xi$ vs $m^2$ are given in Figure \ref{fig:pvsxi}. The relation of coupling constant with lifetime is given in Figure \ref{fig:lifetime-vs-xi}. 
For the vector field, the resonance behavior is qualitatively similar to that of the scalar field owing to the comparable characteristics of their effective potentials. The relative probability distributions, which characterize the resonant behavior of the vector field for various values of the coupling constant $\lambda$, are presented in Figure \ref{fig:P-vec}. The relation of coupling constant with $P_\text{max}$, $m^2$, and lifetime are given in Figures \ref{fig:lambda-m2} and \ref{fig:lambda-tau}. 

In the case of the spinor field, the effective potential is asymmetric. Therefore, we employ the transfer matrix method as an alternative approach to resonance analysis, since this method is applicable to arbitrary potential profiles \citep{Landim2011}. 
For model 1, the effective potential does not exhibit a volcano-like profile. The asymptotic value is $V_{\text{asymp}}=256a^4\eta^2$, only KK modes with energies satisfying $m^2 > V_{\text{asymp}}$ can propagate into the asymptotic region of the extra dimension. We obtain the relationship between the transmission coefficient $T$ and the KK mass for several values of $\eta$, as shown in Figure \ref{fig:spinor-res}.  
For model 2, the effective potential of the spinor field exhibits a different profile, with its asymptotic value approaching zero as $z\rightarrow\pm\infty$. We obtain the logarithm of the transmission coefficient as a function of the KK mode mass squared for different values of the coupling constant $\eta$, as shown in Figure \ref{fig:res-spinor2-05}. As $\eta$ increases, the volcano-like profile of the effective potential becomes more distinct. Therefore, more resonances are produced at higher energy ranges.

This case of nonminimal coupling is a relatively simple one. As future work, more complex couplings such as Horndeski could be examined. Nevertheless, this nonminimal coupling theoretically provides a direct mechanism to regulate the resonance lifetime, allowing us to analyze both shorter-lived modes that leak into the extra dimension and long-lived states that may serve as viable dark matter candidates. Building on this, the study can be extended by mapping the coupling and characteristic brane-scale parameter space more finely to capture ultra-narrow resonance peaks (long lifetimes) with high precision, cross-checking lifetime estimates obtained from peak widths ($\tau \sim 1/\Gamma$) against time-dependent Schr\"odinger wave function evolution simulations to verify bulk leakage and decay dynamics directly, and connecting dimensionally calibrated physical quantities with cosmological observations (such as the CMB, $N_{\text{eff}}$, and dark matter) as well as collider and astrophysical phenomenology for other field species.

\section*{Acknowledgments}
The author gratefully acknowledges Prof. Triyanta (Department of Physics, Institut Teknologi Bandung) for his valuable comments and careful review of the manuscript.

%\clearpage %%Remove this from your manuscript

% Uncomment and use as the case may be
%\begin{theorem} 
%\end{theorem}

% Uncomment and use as the case may be
%\begin{lemma} 
%\end{lemma}



\bibliographystyle{cas-model2-names}

\bibliography{refs}

\end{document}